\documentclass[aps,english,preprint,11pt,a4paper,nofootinbib,secnumarabic]{revtex4}
\usepackage[margin=23mm,headheight=15pt]{geometry}

\usepackage{hyperref}
\usepackage{graphicx}
\usepackage{amsmath, amssymb}
\usepackage{babel}
\usepackage{color}
\usepackage{mathrsfs}
\usepackage{slashed}
\usepackage{setspace}
\usepackage{array}[=2016-10-06]

\usepackage[T1]{fontenc} 
\usepackage[normalem]{ulem} 
\usepackage{float}
\usepackage{epstopdf}
\usepackage{subfigure}
\usepackage{bbm}
\usepackage{makecell}
\UseRawInputEncoding
\usepackage{multirow}

\usepackage{xcolor}

\hypersetup{
 pdftitle={Gauge dependence of caloron boundary terms and local reconstruction of constituent parameters},
 pdfauthor={Zhen Cheng; Guang-zhen Ren},
 pdfsubject={Boundary gauge dependence and local constituent reconstruction in caloron backgrounds}
}
\usepackage{amsthm,bm,enumitem,booktabs,tabularx,placeins}
\newcommand{\dd}{\mathrm d}\newcommand{\ii}{\mathrm i}
\newcommand{\RR}{\mathbb R}\newcommand{\ZZ}{\mathbb Z}
\newcommand{\SU}{\mathrm{SU}}\newcommand{\tr}{\operatorname{tr}}
\newcommand{\Id}{\mathrm{Id}}\newcommand{\diag}{\operatorname{diag}}
\newcommand{\Bcal}{\mathcal B}\newcommand{\Mcal}{\mathcal M}

\newcolumntype{Y}{>{\centering\arraybackslash}X}
\theoremstyle{definition}
\newtheorem{theorem}{Theorem}[section]

\begin{document}

\title{Gauge dependence of caloron boundary terms and local reconstruction of constituent parameters}

\author{Zhen Cheng$^{a}$}
\thanks{E-mail: zjuercz@zju.edu.cn (corresponding author)}

\author{Guang-zhen Ren$^{b}$}
\thanks{E-mail: gzren@zisu.edu.cn (corresponding author)}

\affiliation{
$^{a}$Department of Science Education, Zhejiang International
Studies University, Hangzhou 310023, China\\
$^{b}$Department of Mathematics, Zhejiang International
Studies University, Hangzhou 310023, China
}

\begin{abstract}
We study the gauge dependence of caloron topological charge boundary terms and the local reconstruction of constituent parameters from regional observables that are invariant under gauge transformations. For globally smooth, strictly periodic $\SU(r)$ boundary potentials and gauge transformations ($r\ge2$), the spatial boundary term is integer valued in every boundary gauge if and only if the radial chromomagnetic flux density vanishes pointwise. If the flux density is not identically zero, transformations in this class that extend smoothly and periodically into the ball give this term any real value while preserving the enclosed charge.

Using the exact $\SU(3)$ KvBLL solution and its fermion Green function, we derive expansions at finite separation for regional topological charges, probabilities for the zero mode, and first spatial moments of its density. For widely separated constituents and a known center, regional probabilities including corrections of fourth order locally determine the two neighbor distances and their included angle under the stated rank conditions. First spatial moments supply directional information and, together with probabilities, permit a joint local fit of the center, neighbor positions and thermal holonomy. Numerical tests assess truncation errors and center uncertainty. At observation radii fixed at the core scale, increasing separation improves the local approximation but weakens signals from neighboring constituents. Geometric reconstruction therefore becomes more sensitive to noise.
\end{abstract}

\maketitle

\section{Introduction }

Calorons are classical solutions of the Euclidean Yang-Mills equations with finite action on \(\mathbb R^3\times S^1_\beta\), satisfying self-duality (SD) or anti-self-duality (ASD). The Euclidean time circle has circumference \(\beta=T^{-1}\) in natural units. The Harrington--Shepard (HS) solution has central thermal holonomy, whereas the Kraan--van Baal--Lee--Lu (KvBLL) solution admits nontrivial holonomy and separates into monopole constituents at large separations~\cite{HS,KvB2,LeeLu,KvBn}. The fractional charge of each constituent is set by the gap between the corresponding adjacent holonomy eigenphases. The semiclassical weight of the caloron depends on both holonomy and constituent separation~\cite{Diakonov2004}.

The topological charge density is the divergence of the Chern--Simons current~\cite{CS,Freed}. Its boundary integral splits into a spatial $dAA$ term and a term coupling the temporal potential to radial magnetic flux. Their sum equals the topological charge of the enclosed region and is invariant under strictly periodic gauge transformations defined smoothly throughout that region and preserving the  imposed boundary conditions. The individual contributions, however, need not be gauge invariant. Nakamula and Sumiyama evaluated the HS decomposition in several gauges and asked why the spatial contribution takes integer values~\cite{NS2026}. Starting from the standard transformation law, we establish an integrality criterion and determine the spatial term's range under specified classes of $\SU(r)$ gauge transformations. On a finite sphere with nonvanishing radial flux density, the spatial boundary term can take every real value even with the gauge fixed at infinity.

The localization of a fundamental fermion zero mode depends on its temporal boundary phase~\cite{ZeroMode,GarciaZero,Bruckmann2003}. Lattice studies probe constituent structure through low fermion modes~\cite{GattringerSchaefer2003,Ilgenfritz2014,Larsen2019,Larsen2020} and gluonic charge density~\cite{Mickley2024}. For the classical caloron backgrounds considered here, however, a regional integral that is invariant under gauge transformations need not equal a constituent charge or determine its parameters. At finite separation, the fraction of a constituent profile inside a region and the fields of neighboring constituents both affect these integrals.

Our analysis combines a classification of the spatial boundary term with local reconstruction from invariant densities. We use the known HS and BPS profiles, the KvBLL transfer matrix, and the Green function for the zero mode with the neighbor correction~\cite{HS,PS,GPY,KvBn,ZeroMode,Bruckmann2003}. From these expressions, we derive estimates at finite separation for regional charges, probabilities and spatial moments. These estimates determine which geometric and holonomy parameters can be recovered locally and how truncation and measurement errors propagate.

A central limitation is that the leading spherical profiles combine holonomy phases with inverse neighbor distances, so they do not determine these physical parameters separately. For a known center, corrections of fourth order to regional probabilities locally determine the two neighbor distances and their included angle under the rank conditions of section~\ref{sec:scalar_fourth}. First spatial moments provide the directional information absent from these scalar observables.

Regional probabilities and spatial moments provide a physically interpretable compression of the density data. We assess the information loss using the Fisher framework~\cite{Heavens2000}. The integration weights are fixed by the observables and need not preserve all parameter information.

Sections~\ref{sec:general}--\ref{sec:applications} give the conventions, boundary results and explicit applications. Sections~\ref{sec:resolution} and \ref{sec:inverse_stability} develop regional observables and local inversion. Section~\ref{sec:benchmark} tests the truncation errors, reconstruction and effect of compressing density data.

\section{Gauge conventions and boundary decomposition of topological charge}
\label{sec:general}

\subsection{Gauge conventions and thermal holonomy}

We work on $\RR^3\times S^1_\beta$, with $x_4=t$ and $A_\mu(t+\beta,\bm x)=A_\mu(t,\bm x)$. The gauge potential is defined as $A_\mu:=A_\mu^aT_a$, where the $T_a$ are anti-Hermitian generators normalized by $\tr(T_aT_b)=-\frac12\delta_{ab}$. Traces are taken in the fundamental representation~\cite{GattringerLang2010}. Our anti-Hermitian generators are related to Hermitian generators $t_a$ by $T_a=-\ii t_a$, so $\tr(t_at_b)=\delta_{ab}/2$ gives the normalization above. The curvature of $A_\mu$ is
\begin{equation}
	F_{\mu\nu}=\partial_\mu A_\nu-\partial_\nu A_\mu+[A_\mu,A_\nu].
\end{equation}
With $E_i=F_{i4}$, $B_i=\epsilon_{ijk}F_{jk}/2$ and orientation $\epsilon_{1234}=1$, the topological density and charge are
\begin{equation}
	q(t,\bm x)=-\frac1{4\pi^2}\tr(E_iB_i)
	=\frac1{8\pi^2}E_i^aB_i^a,\qquad Q=\int_0^\beta\dd t\int\dd^3x\,q.
	\label{eq:q}
\end{equation}
The coupling appears in $S_E=-(2g_{\rm YM}^2)^{-1}\int\dd^4x\,\tr(F_{\mu\nu}F_{\mu\nu})$, which obeys $S_E\geq8\pi^2|Q|/g_{\rm YM}^2$~\cite{Shuryak2021}. The explicit backgrounds are ASD, $E_i=-B_i$, and have $Q<0$ when nontrivial. The boundary results in section~\ref{sec:response} do not require SD.

The thermal holonomy is the conjugacy class of the asymptotic Wilson line $P_\infty$, where
\begin{equation}
	P(\bm x)=\mathcal P\exp\left[-\int_0^\beta A_4(t,\bm x)\dd t\right].
	\label{eq:P}
\end{equation}
Here $\mathcal P$ denotes temporal ordering. Strictly periodic gauge transformations conjugate $P$ and preserve its eigenvalues. For regular holonomy, the eigenvalues are pairwise distinct and can be written as $e^{2\pi\ii\xi_j}$, $j=1,\ldots,r$. We choose real representatives of the eigenphases satisfying
\begin{equation*}
\sum_{j=1}^{r}\xi_j=0,
\qquad
\xi_1<\cdots<\xi_r<\xi_1+1,
\end{equation*}
and set $\xi_{r+1}:=\xi_1+1$~\cite{KvBn}. Define the successive eigenphase gaps by
\begin{equation}
	\delta_j:=\xi_{j+1}-\xi_j,
	\qquad j=1,\ldots,r.
	\label{eq:gaps}
\end{equation}
These gaps satisfy $\delta_j>0$ and $\sum_{j=1}^{r}\delta_j=1$. For a magnetically neutral ASD caloron with $Q=-1$ and regular holonomy, the constituent topological charges, inverse core scales, and actions in the limit of large separations are~\cite{LeeLu,KvBn}
\begin{equation}
	Q_j=-\delta_j,\qquad
	v_j=\frac{2\pi\delta_j}{\beta},\qquad
	S_j=\frac{8\pi^2\delta_j}{g_{\rm YM}^2},
	\label{eq:fractions}
\end{equation}
Here $v_j^{-1}$ is the core length. The last gap $\delta_r=1+\xi_1-\xi_r$ labels the Kaluza--Klein constituent~\cite{LeeYi1997}. The charges sum to $-1$ and the actions to $8\pi^2/g_{\rm YM}^2$. Magnetic neutrality constrains the total magnetic charge, while the radial field on a finite sphere can be nonzero.

\subsection{Boundary decomposition and asymptotic conditions}

On the sphere $S_R^2$, with $R=|\bm x|$ and $n_i=x_i/R$, the angular components of the boundary potential are
\begin{equation}
	\begin{gathered}
		a_\theta(t,R,n)=A_i(t,Rn)\,\partial_\theta(Rn_i), \\
		a_\varphi(t,R,n)=A_i(t,Rn)\,\partial_\varphi(Rn_i),
	\end{gathered}
\end{equation}
and the radial chromomagnetic flux per unit solid angle is given by
\begin{equation}
	f_R=\frac{\partial_\theta a_\varphi-\partial_\varphi a_\theta+[a_\theta,a_\varphi]}{\sin\theta}
	=R^2B_r(t,Rn),
	\label{eq:flux}
\end{equation}
Thus $B_r\dd S=f_R\dd\Omega$, where $B_r=n_iB_i$ and $\dd\Omega=\sin\theta\dd\theta\dd\varphi$. The Chern--Simons identity in these conventions is~\cite{CS,Freed}
\begin{equation}
	q=\partial_\mu K_\mu,\qquad
	\label{eq:cs_current}
\end{equation}
where $K_\mu=-\frac1{8\pi^2}\epsilon_{\mu\nu\rho\sigma}
\tr\left(A_\nu\partial_\rho A_\sigma+\frac23A_\nu A_\rho A_\sigma\right)$.
For a smooth, globally defined gauge potential on $S^1_\beta\times B_R$, strict periodicity ensures that the contributions at $t=0$ and $t=\beta$ cancel upon integrating Eq.~\eqref{eq:cs_current}. After integration by parts on $S_R^2$, the boundary integral over $S^1_\beta\times S_R^2$ splits into the $dAA$ and $FA$ terms identified by Nakamula and Sumiyama~\cite{NS2026}. Lee discusses the corresponding decomposition at spatial infinity~\cite{Lee1998}. We denote the $dAA$ term by $\Bcal_R$ and the $FA$ term by $\Mcal_R$. With $\phi_R(t,n)=A_4(t,Rn)$ and $\dot a_A=\partial_t a_A$, we obtain
\begin{align}
	\Bcal_R &=-\frac{1}{8\pi^2}\int_0^\beta\dd t\int\dd\theta\,\dd\varphi\,
	\tr(\dot a_\theta a_\varphi-\dot a_\varphi a_\theta),\label{eq:B}\\
	\Mcal_R &=-\frac{1}{4\pi^2}\int_0^\beta\dd t\int\dd\Omega\,
	\tr(\phi_R f_R).\label{eq:M}
\end{align}
Their sum gives the topological charge inside the sphere,
\begin{equation}
	Q(R) =\int_0^\beta\dd t\int_{|\bm x|<R}\dd^3x\,q
	=\Bcal_R+\Mcal_R.
	\label{eq:sum}
\end{equation}
Singular gauges require contributions from inner boundaries. Nonperiodic representations require temporal endpoint or gauge matching terms~\cite{NS2026,DunneTekin}.

At spatial infinity, we assume uniform convergence of $a_{A,R}$ and its first time and angular derivatives, and of $\phi_R$ and its first angular derivatives. Denoting their limits by $a_A$ and $\phi$, the limiting tangential field strength is
\begin{equation}
	F_{4A,\infty}=\dot a_A-D_A\phi,
	\label{eq:asymptoticconstraint}
\end{equation}
where $D_A\phi=\partial_A\phi+[a_A,\phi]$.
A nonzero limit gives a physical tangential field of order $R^{-1}$ and a divergent radial action integral. Under the convergence assumptions stated above, finite action therefore requires $F_{4A,\infty}=0$, together with sufficient decay of the subleading terms and the other components of the field strength~\cite{NyeSinger}. A nonzero $f_\infty$ corresponds to $B_r=\mathcal O(R^{-2})$ and is compatible with finite action. Conversely, $f_\infty=0$ does not require trivial holonomy: magnetically neutral KvBLL calorons can have regular $P_\infty$. Simultaneous gauge transformations of $a_A$ and $\phi$ preserve the vanishing of $F_{4A,\infty}$ through $F^g_{\mu\nu}=g^{-1}F_{\mu\nu}g$. Transformations smooth throughout the integration region also preserve $S_E$~\cite{TongGauge2018}.

\section[Integrality and gauge dependence of SU(r) boundary terms]{\texorpdfstring{Integrality and gauge dependence of $\SU(r)$ boundary terms}{Integrality and gauge dependence of SU(r) boundary terms}}
\label{sec:response}
We consider globally smooth boundary potentials in matrix form, strictly periodic in time, without imposing SD or stationarity. Let $\mathcal G$ be the group of smooth strictly periodic boundary gauge  transformations and $\mathcal G_0$ its identity component. The condition $f\equiv0$ is pointwise and is stronger than zero integrated magnetic charge. At infinity the convergence assumptions of section~\ref{sec:general} are also imposed.

\subsection{Gauge response of the boundary terms}
Fix $R$ and suppress its subscript. A boundary transformation $g(t+\beta,n)=g(t,n)$ acts as
\begin{equation}	\label{eq:gauge}
	\left\{\begin{aligned}
		&a^g_A = g^{-1}a_A g + g^{-1}\partial_A g,\\
		&\phi^g = g^{-1}\phi g + g^{-1}\dot g,\\
		&f^g = g^{-1}fg.
	\end{aligned}\right.
\end{equation}
Let $\ell_t=g^{-1}\dot g$ and $\ell_A=g^{-1}\partial_Ag$. In the fundamental trace normalization, the winding number is
\begin{equation}
	\nu(g)=\frac1{8\pi^2}\int_0^\beta\dd t\int\dd\theta\dd\varphi\,
	\tr(\ell_t[\ell_\theta,\ell_\varphi])\in\ZZ.
	\label{eq:nu}
\end{equation}
The normalization is common to all $r\ge2$: the embedding $g=\operatorname{diag}(h,I_{r-2})$ preserves the fundamental trace and the winding number of $h\in\SU(2)$.

The boundary Chern--Simons integral can be written as
\begin{equation*}
	\mathcal C(a,\phi)=-8\pi^2\Bcal(a)+2\int\dd t\dd\Omega \tr(\phi f).
\end{equation*}
The standard transformation law on the smooth periodic boundary~\cite{CS,Freed} gives
\begin{equation*}
	\Delta\mathcal C=-8\pi^2\nu(g).
\end{equation*}
Together with $\tr(\phi^g f^g)=\tr(\phi f)+\tr(f\dot g g^{-1})$ and Eq.~\eqref{eq:M}, this yields
\begin{equation}
	\begin{aligned}
		\Delta\Bcal&=\nu(g)+C_f(g),\\
		\Delta\Mcal&=-C_f(g),
		\label{eq:response}
	\end{aligned}
\end{equation}
where $C_f(g)=\frac1{4\pi^2}\int\dd t\dd\Omega\,\tr(f\dot g g^{-1})$
and $\Delta$ denotes the change under $g$; $C_f(g)$ couples the temporal gauge rotation to the radial flux. If $g$ extends smoothly and periodically into the ball, then $\nu(g)=0$. Eq.~\eqref{eq:response}, together with Eq.~\eqref{eq:sum}, therefore gives, at fixed radius $R$,
\begin{equation*}
\Delta Q(R)\equiv Q[A^g;R]-Q[A;R]
=\Delta\Bcal_R+\Delta\Mcal_R=0.
\end{equation*}
Here $Q[A;R]$ denotes the enclosed topological charge evaluated for the gauge potential $A$. This equality expresses its invariance under such smooth, strictly periodic gauge transformations of the bulk field.
Such transformations preserve $q$ and the action density pointwise through conjugation of the field strength. For boundary data alone, Eq.~\eqref{eq:response} gives $\Delta(\Bcal+\Mcal)=\nu(g)$. A nonzero shift obstructs extension of $g$ into the ball. Consequently, the shifted boundary sum cannot be identified with the charge of the original smooth bulk field.

\subsection{Integrality conditions for the boundary terms}
\label{sec:integrality}

For $r\ge2$, the term involving the flux in Eq.~\eqref{eq:response} gives the following integrality criterion.
\begin{theorem}\label{thm:integrality}
	
For the boundary potentials specified above, the following conditions are equivalent:
\begin{enumerate}[label=(\roman*),leftmargin=2.4em,itemsep=0pt,topsep=.3em]
	\item The radial chromomagnetic flux density satisfies \(f(t,\boldsymbol n)\equiv 0\),
	\item For all \(g\in\mathcal G\), \(\mathcal B(a^g)\in\mathbb Z\),
	\item \(\mathcal B(a^g) = \mathcal B(a)\) identically on some \(C^1\) neighborhood of the identity.
\end{enumerate}
	
If $f\equiv0$, there exists a smooth strictly periodic $h(t,\boldsymbol n)\in\SU(r)$ such that $a_A=h^{-1}\partial_Ah$. The spatial term in this representation and its change under a boundary transformation $g\in\mathcal G$ are given by
	\begin{equation}
		\Bcal(a)=\nu(h),\qquad \Bcal(a^g)-\Bcal(a)=\nu(g). \label{eq:integer}
	\end{equation}
\end{theorem}

\begin{proof}
	(i) $\Rightarrow$ (ii) and (iii)\quad Suppose first that $f\equiv0$. Fix a point $p$ on the sphere and solve $\partial_Ah=ha_A$ with $h(t,p)=\Id$. Vanishing angular curvature and the contractibility of closed loops on $S^2$ make parallel transport path independent, giving a unique global solution. Since $a_A$ is traceless and anti-Hermitian, $h\in\SU(r)$. The solution is smooth in $t$ and strictly periodic by uniqueness. Applying Eq.~\eqref{eq:response} to the zero angular potential gives $\Bcal(a)=\nu(h)$; the same equation then implies (ii) and (iii).
	
	(ii) $\Rightarrow$ (iii)\quad If (ii) holds, Eq.~\eqref{eq:response} makes $\Bcal(a^g)$ a continuous function of $g$ in the $C^1$ topology whose values are integers. It is constant on a connected neighborhood of the identity, giving (iii).
	
	(iii) $\Rightarrow$ (i)\quad To prove (iii) $\Rightarrow$ (i), take an arbitrary smooth strictly periodic traceless anti-Hermitian $u(t,n)$ and set $g_s=e^{su}$.
	The path $e^{\tau su}$, $0\le\tau\le1$, connects $g_s$ to the identity, so $\nu(g_s)=0$. Substituting $\partial_tg_s\,g_s^{-1}=s\dot u+s^2[u,\dot u]/2+\mathcal{O}(s^3)$ into Eq.~\eqref{eq:response} gives
	\begin{equation}
		\Delta\Bcal=\frac{s}{4\pi^2}\int\tr(f\dot u)\dd t\dd\Omega
		+\frac{s^2}{8\pi^2}\int\tr(f[u,\dot u])\dd t\dd\Omega+\mathcal{O}(s^3).
		\label{eq:quadratic}
	\end{equation}
	Condition (iii) sets the linear coefficient to zero for every $u$. Integration by parts over one temporal period gives
	\begin{equation}
		0=\int\tr(f\dot u)\dd t\dd\Omega
		=-\int\tr(\dot f u)\dd t\dd\Omega.
	\end{equation}
	Taking $u=\dot f$ and using the negative definiteness of the trace pairing on anti-Hermitian matrices gives $\dot f=0$. If this static $f$ is nonzero, there are smooth traceless anti-Hermitian functions $X(n),Y(n)$ supported in a nonvanishing angular region such that
	\begin{equation}
		I=\int\dd\Omega\,\tr(f[X,Y])\ne0.
	\end{equation}
	To construct them, diagonalize $f(n_0)=\sqrt{-1} U\diag(\lambda_1,\ldots,\lambda_r)U^{-1}$ at a point where $f(n_0)\ne0$, with real $\lambda_a$ and unitary $U$. Tracelessness and nonvanishing imply $\lambda_j\ne\lambda_k$ for some pair. Let $E_{jk}$ have unit $(j,k)$ entry and all other entries zero. The matrices $X_0=U(E_{jk}-E_{kj})U^{-1}$ and $Y_0=\ii U(E_{jk}+E_{kj})U^{-1}$ satisfy $\tr(f(n_0)[X_0,Y_0])=-2(\lambda_j-\lambda_k)\ne0$. This trace retains its sign near $n_0$. Multiplying both matrices by a real smooth cutoff supported in that neighborhood gives $X,Y$ with $I\ne0$, without restricting the full field to an $\SU(2)$ block. Set $\mu=2\pi/\beta$ and choose $u(t,n)=[\cos(\mu t)-1]X(n)+\sin(\mu t)\,Y(n)$. Then
	\begin{equation*}
		\int_0^\beta[u,\dot u]\dd t=2\pi[X,Y],
	\end{equation*}
	and
	\begin{equation*}
		\Delta\Bcal=\frac{s^2}{4\pi}I+\mathcal{O}(s^3).
	\end{equation*}
This contradicts local constancy in condition (iii), so $f\equiv0$.
\end{proof}
Integrality in one gauge is insufficient: a static spatial potential has $\Bcal=0$ even when $f\ne0$. Eq.~\eqref{eq:quadratic} distinguishes the linear response of flux that varies with time from the quadratic non-Abelian response of static flux.

\subsection{Range of continuous response under nonvanishing flux}
\label{sec:response_range}

For transformations that extend smoothly into the ball, the regional charge is invariant, but the spatial term has the following range.
\begin{theorem}\label{thm:range}
	For the boundary data considered here, let $\mathcal G_{\rm ext}$ denote the smooth, strictly periodic gauge transformations that extend smoothly and periodically into the ball. Then
	\begin{equation}
		\left\{\Bcal(a^g):g\in\mathcal G_{\rm ext}\right\}
		=\begin{cases}
			\{\Bcal(a)\},&f\equiv0,\\
			\RR,&f\not\equiv0.
		\end{cases}
		\label{eq:range}
	\end{equation}
	If \(f\not\equiv 0\), every real value can be realized by a smooth, strictly periodic transformation given by a single exponential \(g=e^{U}\), where $U$ is a function taking values in the traceless anti-Hermitian matrices, and \(\|g-\Id\|_{C^0}\) may be made arbitrarily small. The $C^0$ norm bounds the transformation itself, not its derivatives.
\end{theorem}
\begin{proof}
For $f\equiv0$, Eq.~\eqref{eq:response} and the vanishing winding number of a transformation admitting a smooth interior extension give $\Delta\Bcal=0$. Suppose instead that $f(t_0,\bm n_0)\ne0$. The local construction above gives smooth traceless anti-Hermitian functions $X(\bm n)$ and $Y(\bm n)$ that are independent of time. Choosing their signs and a sufficiently small time interval $J$ around $t_0$ ensures $I(t)=\int\dd\Omega\,\tr(f[X,Y])>0$ on $J$. Choose a smooth real function $\eta$ on $S^1_\beta$ with
$\eta\not\equiv0$ and $\operatorname{supp}\eta\subset J$.
For $\varepsilon=\pm1$, $k=1,2,\ldots$, and $s\in\mathbb R$, define
\begin{equation}
	\begin{aligned}
		u_k^\varepsilon(t,\bm n) &= \eta(t)\bigl[\cos(k\mu t)\,X(\bm n)
		+ \varepsilon\sin(k\mu t)\,Y(\bm n)\bigr],\\
		g_{s,k}^\varepsilon(t,\bm n) &= \exp\!\bigl(s\,u_k^\varepsilon(t,\bm n)\bigr).
	\end{aligned}
\end{equation}
The path $g_{\tau s,k}^\varepsilon$, $0\le\tau\le1$, is a homotopy from the identity to $g_{s,k}^\varepsilon$. Hence $g_{s,k}^\varepsilon$ has zero winding. Write $u=u_k^\varepsilon$, $g=g_{s,k}^\varepsilon$ and
$\dot u=\partial_tu$. Since $u$ is uniformly bounded and $\dot u=\mathcal O(k+1)$, the right logarithmic derivative satisfies, for $|s|\le1$,
\begin{equation}
 (\partial_tg)g^{-1}
 =s\dot u+\frac{s^2}{2}[u,\dot u]+R_{s,k}^\varepsilon,
\end{equation}
where $\|R_{s,k}^\varepsilon\|_{\mathrm{op}}
 \le C|s|^3(k+1).$
The estimate holds uniformly on the boundary, with $C$ independent of $s$, $k$ and $\varepsilon$. Integrating the coefficient of $s$ in  Eq.~\eqref{eq:response} by parts over the time circle gives
\begin{equation*}
L_k^\varepsilon
=\frac{1}{4\pi^2}\int_0^\beta\dd t\int\dd\Omega\,
\tr(f\,\partial_t u_k^\varepsilon)
=-\frac{1}{4\pi^2}\int_0^\beta\dd t\int\dd\Omega\,
\tr((\partial_t f)u_k^\varepsilon).
\end{equation*}
Since $f$ is fixed and $u_k^\varepsilon$ is uniformly bounded, $L_k^\varepsilon$ is bounded independently of $k$ and
$\varepsilon$. Moreover,
$[u_k^\varepsilon,\dot u_k^\varepsilon]
=\varepsilon k\mu\eta^2[X,Y]$, so
\begin{equation}
 \Delta\Bcal
 =sL_k^\varepsilon+\varepsilon c s^2k
 +E_{s,k}^\varepsilon,
\end{equation}
where $|L_k^\varepsilon|\le C_L,$ $|E_{s,k}^\varepsilon|\le C_E|s|^3(k+1)$ and $c=\frac{\mu}{8\pi^2}\int_0^\beta\eta^2I(t)\,\dd t>0.$ The constants $C_L$ and $C_E$ are independent of $k$ and $\varepsilon$, and the remainder estimate holds for $|s|\le1$.

Choose $0<s_0\le1$ such that $2C_Es_0<c/2$. For every integer $k\ge1$, the remainder satisfies
\begin{equation*}
|E_{s_0,k}^{\varepsilon}|
\le 2C_Es_0^3k
<\frac{c}{2}s_0^2k.
\end{equation*}
The linear term is bounded independently of $k$. Consequently, as $k\to\infty$, the responses for $\varepsilon=1$ and $\varepsilon=-1$ tend to $+\infty$ and $-\infty$, respectively.

For any prescribed response, choose $\varepsilon$ and a finite $k$ sufficiently large, and then vary $s$ continuously from zero to $s_0$. The intermediate value theorem gives the desired value. Since $u_k^\varepsilon$ is uniformly bounded, $s_0$ can be chosen arbitrarily small before increasing $k$. Thus $\|g-\Id\|_{C^0}$ can also be made arbitrarily small. Both signs are obtained using the same time window, without assuming symmetry under time reversal of the background.
	
For a target sphere of radius $R>2R_0$, choose a smooth radial cutoff $\chi$ such that $\chi(r)=0$ for $r\le R_0$ and $\chi(r)=1$ for $r\ge 2R_0$. A smooth extension of $g=e^U$ into the ball is given by
\begin{equation}
	\widetilde g(t,r,\bm n)=\exp\!\bigl[\chi(r)U(t,\bm n)\bigr].
	\label{eq:extension}
\end{equation}
This transformation is the identity near the origin, agrees with $g$ near the target sphere, and is strictly periodic in time. The same formula also realizes $g$ at spatial infinity, since $\chi(r)=1$ for all $r\ge 2R_0$.
\end{proof}

The construction uses rapid temporal variation. For $g\in\mathcal G_{\rm ext}$ the winding vanishes, and Cauchy--Schwarz applied to Eq.~\eqref{eq:response} gives
\begin{equation*}
	|\Delta\Bcal|=|C_f(g)|\le \frac{1}{4\pi^2}
	\|f\|_{L^2}\,\|\dot g g^{-1}\|_{L^2}.
\end{equation*}
Both norms use the Hilbert--Schmidt matrix norm and the measure $\dd t\,\dd\Omega$ on the boundary. At fixed flux, a uniform bound on the temporal derivative therefore bounds the response. A bound on $\|g-\Id\|_{C^0}$ alone still permits the full range in Theorem~\ref{thm:range}.

\subsection{Global extension and boundary contributions}
\label{sec:boundary_completion}
For $r\ge2$, a strictly periodic boundary transformation extends smoothly into $S^1_\beta\times B^3$ if and only if $\nu(g)=0$. Necessity follows by integrating the conserved winding number current over the ball. Conversely, $\pi_1(\SU(r))=\pi_2(\SU(r))=0$ and $\pi_3(\SU(r))=\ZZ$, so maps from the boundary of dimension three $S^1_\beta\times S^2$ are classified by $\nu$. When $\nu(g)=0$, a smooth homotopy from the identity to $g$, constant near its endpoints, gives a radial extension that is the identity near the origin. Eq.~\eqref{eq:extension} is the explicit extension for a single exponential. Thus $\mathcal G_{\rm ext}=\mathcal G_0$.

For the full boundary transformation group $\mathcal G$, integer shifts $\Delta\Bcal=\nu(g)$ give the range $\ZZ$ when $f\equiv0$ (Theorem~\ref{thm:integrality}); arbitrary winding can be realized through an $\SU(2)$ block. When $f\not\equiv0$, Eq.~\eqref{eq:range} already gives the full real range within $\mathcal G_0=\mathcal G_{\rm ext}$.

Let $z_r=e^{2\pi\ii/r}$ and fix $\ell\in\{0,\ldots,r-1\}$. Consider a gauge transformation satisfying
\begin{equation}
	g(t+\beta,\bm n)=z_r^\ell g(t,\bm n).
	\label{eq:center_periodicity}
\end{equation}
To separate the central multiplier from the strictly periodic part of $g$, set
\begin{equation*}
H_\ell=\frac{2\pi\ii\ell}{r}\diag(1,\ldots,1,1-r),
\qquad w_\ell(t)=\exp\!\bigl(tH_\ell/\beta\bigr).
\end{equation*}
Since $\exp(H_\ell)=z_r^\ell I_r$, the function $w_\ell$ has the same temporal multiplier as $g$. Thus $h=w_\ell^{-1}g$ is strictly periodic. The transformed gauge potential also remains strictly periodic because the multiplier is constant and central. Since $w_\ell$ has no angular dependence, its winding integral vanishes. The mixed term in the product formula is a total derivative with a primitive periodic in time, so $\nu(g)=\nu(h)\in\ZZ$ and Eq.~\eqref{eq:response} remains valid. This uses a fixed central multiplier; noncentral endpoint matching requires additional terms. The phase of a fermion in the fundamental representation also shifts, as specified in section~\ref{sec:su3}.

\label{sec:inner_proof}
A potential singular only at the origin can still have smooth data on each sphere of positive radius. To compute the bulk charge in this representation, excise a ball of radius $\varepsilon$ and include its inner boundary. Let $A^{\rm reg}$ be smooth and strictly periodic near the origin and $A^{\rm sing}=(A^{\rm reg})^q$, with $q$ smooth away from the origin and periodic up to a fixed central element. For $q_\varepsilon(t,n)=q(t,\varepsilon n)$, assume
\begin{equation}
	\sup_{0<\varepsilon<\varepsilon_0}\int_0^\beta\!\dd t\int\!\dd\Omega\,
	|\dot q_\varepsilon q_\varepsilon^{-1}|<\infty,
	\label{eq:inner_bound_assumption}
\end{equation}
where the norm is fixed. Smoothness of $A^{\rm reg}$ gives $a_A^{\rm reg},\dot a_A^{\rm reg}=\mathcal{O}(\varepsilon)$, $f^{\rm reg}=\mathcal{O}(\varepsilon^2)$ and $\phi^{\rm reg}=\mathcal{O}(1)$, so both 
untransformed boundary terms are $\mathcal{O}(\varepsilon^2)$. The flux response obeys
\begin{equation*}
|C_{f^{\rm reg}}(q_\varepsilon)|
\leq C\varepsilon^2\int_0^\beta\dd t\int\dd\Omega\,
|\dot q_\varepsilon q_\varepsilon^{-1}|
=\mathcal{O}(\varepsilon^2),
\end{equation*}
with $C$ independent of $\varepsilon$. Eq.~\eqref{eq:response}, using the outward normal of the small ball, gives
\begin{equation}
	\Bcal_\varepsilon(A^{\rm sing})=\nu(q_\varepsilon)+\mathcal{O}(\varepsilon^2),\qquad
	\Mcal_\varepsilon(A^{\rm sing})=\mathcal{O}(\varepsilon^2).
	\label{eq:inner_winding_estimate}
\end{equation}
Smooth variation with radius leaves $\nu(q_\varepsilon)$ unchanged. With the orientation of the excised domain, the combined inner contribution is $-\nu(q_\varepsilon)-Q[A^{\rm reg};\varepsilon]=-\nu(q_\varepsilon)+\mathcal O(\varepsilon^3)$, since the charge density of $A^{\rm reg}$ is smooth. The HS example in Appendix~\ref{app:hs_proof}  shows that the $\mathcal O(\varepsilon^2)$ estimates for the separate terms in Eq.~\eqref{eq:inner_winding_estimate} are sharp.

\label{sec:fixed_boundary}
To fix the asymptotic data, it suffices that $a_{A,R}\to a_A$ uniformly with first time and angular derivatives, and $g_R\to\Id$ uniformly through second derivatives. Then $a_{A,R}^{g_R}=g_R^{-1}a_{A,R}g_R+g_R^{-1}\partial_Ag_R$ has the same limit through first derivatives. With the convergence of $\phi_R$ from section~\ref{sec:general}, both $\Bcal_\infty$ and $\Mcal_\infty$ are unchanged. The unrestricted range in Eq.~\eqref{eq:range} allows transformations outside this class.

For a smooth representation periodic up to the center with $f_\infty=0$, one has $Q=\Bcal_\infty\in\ZZ$ and $\Mcal_\infty=0$. If an exterior representation instead makes the spatial potential static, $\Bcal_\infty=0$; a nonzero total charge must then be recovered from singularities, temporal matching or angular patch contributions.

\label{sec:constituent_criterion}

At a finite sphere with $f_R\not\equiv0$, Theorem~\ref{thm:range} realizes every $\Bcal_R$ with $g=e^U$. Multiplying $U$ by a smooth radial cutoff equal to one near the sphere and zero near the origin and beyond a larger sphere fixes the gauge at infinity without changing this response. Thus any function $\mathcal F(\Bcal_R)$ invariant under these transformations must be constant, without a continuity assumption on $\mathcal F$.

Vanishing $f_\infty$ does not ensure $f_R=0$ at finite radius. The HS, BPS and embedded $\SU(3)$ fields below illustrate this distinction and introduce the invariant densities used for constituent analysis.

\section[SU(2) and SU(3): boundary decomposition and regional observables]{\texorpdfstring{$\SU(2)$ and $\SU(3)$: boundary decomposition and regional observables}{SU(2) and SU(3): boundary decomposition and regional observables}}\label{sec:applications}
\label{sec:su2}

The HS field illustrates the criterion for vanishing flux, the BPS field the continuous response at nonzero flux, and singular gauges the winding contribution at the inner boundary. Their charge profiles and the fermion probes below provide the reference for the full $\SU(3)$ analysis.

\subsection{HS boundaries and the BPS limit}
Set $\mu=2\pi/\beta$ and let $\lambda>0$ denote the HS size parameter, with dimensions of length. In the smooth periodic magnetic gauge, the known HS solution of finite size has $f_\infty=0$, $(\Bcal_\infty,\Mcal_\infty)=(-1,0)$ and $Q=-1$~\cite{HS,NS2026}. Its vanishing flux realizes the integrality criterion of section~\ref{sec:integrality}.

With identity temporal matching, $P_\infty=-\Id$ in the smooth magnetic gauge and $P_\infty=\Id$ in the usual singular representation. Their antiperiodic transformation must also act on the temporal matching matrix when comparing representations of the same field~\cite{HS,NS2026,DunneTekin}.

At fixed $\beta$ and spatial radius, $\lambda\to\infty$ gives the BPS monopole with $v=\mu$~\cite{NS2026}. The static BPS field with general $v>0$ has $f_\infty=\ii n\cdot\bm\sigma/2$, $\Bcal_\infty=0$ and $\Mcal_\infty=Q=-\beta v/(2\pi)$ in our conventions~\cite{PS}. Thus the limits of large size and large radius do not commute: convergence to the BPS field on fixed regions does not preserve the asymptotic condition of vanishing flux.

For a ball of radius $R$ centered on the monopole, the BPS solution~\cite{PS,Rossi} gives the enclosed topological charge
\begin{equation}
	Q(R)=-\frac{\beta v}{2\pi}\,W(vR).
	\label{eq:profiles}
\end{equation}
With $x=vR$, the charge profile is $W(x)=H(x)[1-K(x)^2]$, where $H(x)=\coth x-1/x$ and $K(x)=x/\sinh x$.

For the BPS field with nonzero asymptotic flux, take $T_j=-\ii\sigma_j/2$, $X=T_1$, and $Y(\bm n)=n_3T_2-n_2T_3$. For $s\in\mathbb R$, consider the boundary gauge transformation
\begin{equation}
	g_s(t,\bm n)
	=\exp\!\left\{s\bigl[(\cos(\mu t)-1)X
	+\sin(\mu t)\,Y(\bm n)\bigr]\right\}.
	\label{eq:gexplicit}
\end{equation}
Since $\mu\beta=2\pi$, this family is strictly periodic in $t$. Let $b(s)=C_{f_\infty}(g_s)$. Since $g_s$ is homotopic to the identity, $\nu(g_s)=0$. Applying Eq.~\eqref{eq:response} to the static BPS field gives, for all real $s$,
\begin{equation}
	\Bcal_\infty(s)=b(s),\qquad
	\Mcal_\infty(s)=-\frac{\beta v}{2\pi}-b(s).
	\label{eq:bseries}
\end{equation}
For the transformation in Eq.~\eqref{eq:gexplicit}, the angular integral $\int\dd\Omega\,\tr(f_\infty[X,Y])=4\pi/3$ fixes the quadratic coefficient. The cubic term integrates to zero by symmetry under $n_1\mapsto -n_1$. Thus $b(s)=s^2/3+\mathcal{O}(s^4)$ as $s\to0$.

This family extends smoothly into the interior, preserving $q$ and $S_E$ while changing the asymptotic representative. It illustrates continuous variation; the full real range follows from Theorem~\ref{thm:range}. Transformations fixing the asymptotic data are treated in section~\ref{sec:fixed_boundary}.

For an HS caloron of finite size, the dipole far field gives $F=\mathcal O(r^{-3})$~\cite{GPY,GrandouHofmann}. The resulting density $q=\mathcal O(r^{-6})$ gives an exterior charge of order $R^{-3}$.

We use the singular gauge transformation and its known inner and outer boundary contributions~\cite{NS2026}. The transformation $q_m$ is reproduced in Appendix~\ref{app:hs_proof}. It has winding $m\in\ZZ$, satisfies $q_m(t+\beta)=(-1)^m q_m(t)$ and obeys Eq.~\eqref{eq:inner_bound_assumption}. The known inner contributions are $(\Bcal_{\rm in},\Mcal_{\rm in})=(-m,0)$, with the orientation of the inner boundary. The outer contributions are $(m-1,0)$ for HS fields of finite size and $(0,m-1)$ in the BPS limit $v=\mu$. In both cases $Q=-1$: the inner boundary compensates the winding contribution, as required by Eq.~\eqref{eq:inner_winding_estimate}. Appendix~\ref{app:hs_proof} gives the correction at finite radius and establishes its quadratic order.

\subsection[SU(3) backgrounds and fermion probes]{\texorpdfstring{$\SU(3)$ backgrounds and fermion probes}{SU(3) backgrounds and fermion probes}}
\label{sec:su3}
Use the standard block embedding $\jmath(u)=\operatorname{diag}(u,1)$, $\jmath_*(X)=\operatorname{diag}(X,0)$~\cite{FoscoloRoss}. Embed the BPS spatial field as $A_i^{(3)}=\jmath_*(A_{i,v}^{(2)})$ and take $A_4^{(3)}=\jmath_*(A_{4,v}^{(2)})+cC$, where $C=\ii\operatorname{diag}(1,1,-2)$. Since $cC$ is constant and commutes with the embedded field, the enclosed charge retains the BPS profile given in Eq.~\eqref{eq:profiles}. At $v=2\pi/(3\beta)$ and $c=v/2$, the holonomy has eigenvalues $\{1,e^{-2\pi\ii/3},e^{2\pi\ii/3}\}$. This magnetically charged monopole has total charge $Q=-\beta v/(2\pi)=-1/3$ and action $S_E=8\pi^2/(3g_{\rm YM}^2)$.

On the sphere of radius $R$, the radial cutoff in Eq.~\eqref{eq:extension} replaces $s$ by $s\chi(R)$ in Eq.~\eqref{eq:gexplicit}. The embedded transformation is therefore $\jmath(g_{s\chi(R)})$. For the static BPS field, $f_R=[1-K(vR)^2]f_\infty$ and $\Bcal_R(0)=0$. Since $C_f(g)$ in Eq.~\eqref{eq:response} is linear in $f$, the two boundary contributions for any real $s$ are
\begin{equation}
	\Bcal_R(s)=\bigl[1-K(vR)^2\bigr]\,b\bigl(s\chi(R)\bigr),\qquad
	\Mcal_R(s)=Q(R)-\Bcal_R(s).
	\label{eq:finitecancel}
\end{equation}
Here $Q(R)$ is the enclosed BPS charge in Eq.~\eqref{eq:profiles}. The changes in the two boundary terms cancel at every radius.

For winding $m$, the embedded BPS field has inner contributions $(-m,0)$ and outer contributions $(0,m-\beta v/(2\pi))$. Appendix~\ref{app:embedded_completion} constructs the transformation periodic up to the center and gives the small sphere correction. The full $\SU(3)$ KvBLL caloron is magnetically neutral, with separated constituent charges $-\delta_j$ and total $Q=-1$~\cite{KvBn}; at the same holonomy with center symmetry, each constituent charge is $-1/3$. A smooth periodic representation has $f_\infty=0$ and $(\Bcal_\infty,\Mcal_\infty)=(-1,0)$; finite spheres can still have nonzero flux.

We use the standard fermion probes in the fundamental representation with $\psi(t+\beta,\bm x)=e^{2\pi\ii\alpha}\psi(t,\bm x)$, $\alpha\in\RR/\ZZ$; thermal antiperiodicity corresponds to $\alpha=1/2$~\cite{ZeroMode,GarciaZero}. Smooth strictly periodic gauge transformations preserve the spectrum and density of the zero mode at fixed $\alpha$. For $\xi_j<\alpha<\xi_{j+1}$, the zero mode localizes on constituent $j$ at large separation, with asymptotic decay scale set by $m_\alpha=(2\pi/\beta)\min\{\alpha-\xi_j,\xi_{j+1}-\alpha\}$~\cite{ZeroMode,Bruckmann2003}. The integer Dirac index is distinct from the fractional constituent charge~\cite{NyeSinger,PoppitzUnsal}. We keep probe phases away from interval endpoints, where $m_\alpha$ vanishes.

A transformation satisfying $g(t+\beta)=e^{2\pi\ii\ell/r}g(t)$ instead shifts the fermion boundary phase to $\alpha-\ell/r$. It therefore generally changes the spectral problem at fixed $\alpha$. Our phase scans vary the probe boundary condition while keeping the classical background fixed.

The embedded field supplies the explicit example of the boundary response. For the full $\SU(3)$ KvBLL caloron, section~\ref{sec:resolution} instead uses the topological charge density and the density of the zero mode, both invariant under gauge transformations, to study constituent localization and reconstruction.

\section[SU(3) KvBLL observables and local expansions]{\texorpdfstring{$\SU(3)$ KvBLL observables and local expansions}{SU(3) KvBLL observables and local expansions}}
\label{sec:resolution}
Section~\ref{sec:response} rules out extracting constituent information from the spatial boundary term alone on a sphere with nonvanishing radial flux. We integrate the gauge invariant densities obtained from the KvBLL solution and its fermion Green function over the sphere's interior. We then determine which constituent parameters can be recovered from these integrals. We distinguish growing regions that recover constituent charges from fixed core regions used for local reconstruction.

\subsection{Regional observables and isolated profiles}
For the ASD fields considered here, the topological charge density 	$q(t,\bm x)$ defined in Eq.~\eqref{eq:q} is nonpositive. We therefore 	set $p(t,\bm x)=-q(t,\bm x)$. The density of the zero mode $\rho_\alpha=\psi_\alpha^\dagger\psi_\alpha$ is normalized to unity over $S^1_\beta\times\mathbb R^3$. For the ball $B_R(\bm y_j)$ of radius $R$ centered at {the exact position parameter $\bm y_j$ of} constituent $j$, we define the magnitude of the regional topological charge and the probability of the zero mode by
\begin{equation}
	\begin{aligned}
		C_j(R)
		&=\int_0^\beta\dd t\int_{B_R(\bm y_j)}
		p(t,\bm x)\,\dd^3x,\\
		P_j(R,\alpha)
		&=\int_0^\beta\dd t\int_{B_R(\bm y_j)}
		\rho_\alpha(t,\bm x)\,\dd^3x.
	\end{aligned}
	\label{eq:CP}
\end{equation}

The density integrated over time is $\bar\rho_\alpha=\int_0^\beta\rho_\alpha\dd t$, without division by $\beta$. Both integrals are dimensionless, and the regional topological charge is $-C_j$. {For general numerical fields, one would need} a prescription for the center that is invariant under gauge transformations. These integrals use the full classical density. In contrast, lattice cluster analyses identify topological objects in smoothed gauge fields~\cite{Ilgenfritz2005}. For an isolated constituent, Eq.~\eqref{eq:profiles} gives $C_j(R)=\delta_j W(v_jR)$.

With $x=v_jR$, the relative charge error is $E_Q(x)=1-W(x)$. The expansion  $1-W(x)=1/x+\mathcal{O}(x^2e^{-2x})$ gives the exterior charge
\begin{equation}
	\delta_j-C_j(R)=\frac{\beta}{2\pi R}
	+\mathcal{O}\!\left(\delta_j x^2e^{-2x}\right).
	\label{eq:leakage}
\end{equation}

On the target interval, {let $\eta=(\alpha-\xi_j)/\delta_j\in(0,1)$ denote the relative probe phase and set} $v=2\pi\delta_j/\beta$ and $x=vR$, so $m_\alpha=v\min(\eta,1-\eta)$. Using the density of the zero mode in the limit of an isolated constituent~\cite{ZeroMode}, we integrate over one period and a ball of radius $R$ to obtain
\begin{equation}
	P_\eta(x)=F_\eta(x)-xF_\eta'(x),\qquad
	\label{eq:Peta}
\end{equation}
where ${{F}_{\eta }}(x)={2\sinh (\eta x)\sinh [(1-\eta )x]}/{\sinh x}\;.$ The prime denotes differentiation with respect to $x$, and the normalization gives $P_\eta(\infty)=1$. At the midpoint, $1-P_{1/2}(x)=2(1+x)e^{-x}+\mathcal O(xe^{-2x})$. The exponential probability tail and algebraic charge tail imply that strong localization of the zero mode need not ensure a regional charge close to $\delta_j$.

For a ball of radius $R$ centered at constituent $j$, the relative deviation of the enclosed charge magnitude from $\delta_j$ and the probability of finding the zero mode outside the ball are
\begin{equation}
	E_{Q,j}(R)=\frac{|C_j(R)-\delta_j|}{\delta_j},
	\qquad E_{\psi,j}(R,\alpha)=1-P_j(R,\alpha).
\end{equation}
Let $d_j^{\min}=\min_{k\ne j}|\bm y_j-\bm y_k|$ be the distance from constituent $j$ to its nearest neighbor. For prescribed tolerances $\varepsilon_Q$ and $\varepsilon_\psi$, the admissible radii at probe phase $\alpha$ form the window
\begin{equation}
	\mathcal W_j(\alpha)=
	\left\{R\in\left(0,\tfrac12 d_j^{\min}\right)
	\;\middle|\;
	E_{Q,j}(R)\le\varepsilon_Q,\quad
	E_{\psi,j}(R,\alpha)\le\varepsilon_\psi
	\right\}.
	\label{integrated-eq:window}
\end{equation}

We impose the upper bound on $R$ to keep balls centered on different constituents disjoint. Parameter identifiability requires the additional conditions of section~\ref{sec:inverse_stability}. For the isolated profiles, define $W(x_Q)=1-\varepsilon_Q$ and $P_\eta(x_\psi)=1-\varepsilon_\psi$. In this isolated approximation, the window is nonempty precisely when $\max\{x_Q,x_\psi\}/v<d_j^{\min}/2$. The charge radius scales as $x_Q\simeq\varepsilon_Q^{-1}$ at small tolerance, whereas the probability radius grows as $m_\alpha^{-1}$ near an interval endpoint. Section~\ref{sec:benchmark} compares these isolated thresholds with the full solution.

\subsection{Exact formulas for regional observables}
\label{sec:fullkvbll}
Henceforth we use the Euclidean time period $\beta$ as the unit of length and set  $\beta=1$. Physical lengths and inverse lengths are recovered by multiplying their dimensionless values by $\beta$ and $\beta^{-1}$, respectively. For the $\SU(3)$ KvBLL solution with $Q=-1$, the magnitude of the topological charge density in Eq.~\eqref{eq:CP} is $p(t,\bm x)=-q(t,\bm x)$ in our ASD convention. The action density gives~\cite{KvBn}
\begin{equation}
	p(t,\bm x)=-\frac1{16\pi^2}(\partial_t^2+\nabla^2)^2\log\Psi(t,\bm x).
	\label{eq:exactp}
\end{equation}
Here $\Psi=\mathcal T-\cos(2\pi t)$, with $\mathcal T=\tfrac12\tr(\mathsf A_3\mathsf A_2\mathsf A_1)$ and $h=\operatorname{arcosh}\mathcal T$. Write $r_j=|\bm x-\bm y_j|$. For $\xi_j<\alpha<\xi_{j+1}$,  Appendix~\ref{app:fullkvbll} specifies the transfer matrices, their cyclic product $\mathsf U_j$, the vectors $\bm v_j,\bm w_j$ and the conversion to our ASD convention.

Starting from the exact diagonal Green function~\cite{ZeroMode}, we obtain its integral over one period as
\begin{equation}
	\overline{\widehat f}_\alpha(\bm x)=\frac\pi{r_j}
	\frac{\bm v_j^T\mathsf U_j\bm w_j}{\sqrt{\mathcal T^2-1}}.
	\label{eq:exact_fbar}
\end{equation}
Write $\langle F\rangle_\Omega=(4\pi)^{-1}\int_{S^2}F(\bm n)\,\dd\Omega$ and set $\bar h_j(R)=\langle h(\bm y_j+R\bm n)\rangle_\Omega$.
Since $\int_0^1\log\Psi(t,\bm x)\,\dd t=h(\bm x)-\log 2$, and the time derivatives in Eq.~\eqref{eq:exactp} integrate to zero by periodicity, the time integral of $p$ is $-(\nabla^2)^2h/(16\pi^2)$.
Integrating the density of the zero mode over one temporal period gives
\begin{equation*}
\bar\rho_\alpha(\bm x)\equiv\int_0^1\rho_\alpha(t,\bm x)\,\dd t
=-\frac{1}{4\pi^2}\nabla^2\overline{\widehat f}_\alpha(\bm x).
\end{equation*}
The spherical mean of the spatial Laplacian satisfies
\begin{equation*}
\bigl\langle\nabla^2 h(\bm y_j+R\bm n)\bigr\rangle_\Omega
=\bar h_j''(R)+\frac{2}{R}\bar h_j'(R).
\end{equation*}
Applying the divergence theorem to the ball integrals in Eq.~\eqref{eq:CP} and using this identity for the charge integral, we obtain
\begin{equation}
	C_j(R)=-\frac1{4\pi}\left[R^2\bar h_j'''(R)+2R\bar h_j''(R)-2\bar h_j'(R)\right]\label{eq:exact_sphere_C}
\end{equation}
and
\begin{equation}
	P_j(R,\alpha)=-\frac{R^2}\pi
	\left\langle\partial_R\overline{\widehat f}_\alpha(\bm y_j+R\bm n)\right\rangle_\Omega.
	\label{eq:exact_sphere_P}
\end{equation}
Primes denote differentiation with respect to $R$. In Eq.~\eqref{eq:exact_sphere_P}, the radial derivative is taken at fixed $\bm n$.

\subsection{Neighbor corrections and spherical averaging}

We write $\bm y_\ell=D\bm a_\ell$, {where $D>0$ is the separation scale and the fixed vectors $\bm a_\ell$ specify the shape,} and let $D\to\infty$ with the nondegenerate shape and positive holonomy gaps held fixed. The estimates are uniform for $R_0\le R\le R_1$ and $\eta_0\le\eta\le1-\eta_0$, where $0<R_0\le R_1<\infty$ and $\eta_0>0$. Constants depend on these data. Growing radii require the separate estimate in section~\ref{sec:charge_matching}. Phases approaching endpoints are excluded.

Center symmetric $\SU(3)$ holonomy has three positive gaps of $1/3$ and lies within this regime. A closing holonomy gap and a probe phase approaching an interval endpoint are separate limits. For the fixed shape $\bm y_\ell=D\bm a_\ell$, the physical neighbor distances are $\beta D|\bm a_{j\pm1}-\bm a_j|$. Their distribution at a given temperature requires ensemble data.

The constituents labeled $j-1$ and $j+1$ are the neighbors of constituent $j$ in the cyclic ordering of the holonomy eigenphases. Denote their distances from $\bm y_j$ by $d_{j,\pm}=|\bm y_{j\pm1}-\bm y_j|$, and define
\begin{equation}
 a_j=b_{j,-}+b_{j,+}.
	\label{eq:neighbor_a}
\end{equation}
Here $b_{j,\pm}=1/(2d_{j,\pm})$ are the parameters proportional to inverse distances of the two cyclic neighbors, and $a_j$ is their sum. Define the local parameters {(the superscript $\mathrm{loc}$ denotes an effective parameter of the retained local profile)}
\begin{equation}
	v_j^{\rm loc}=v_j+a_j,\qquad
	\eta_j^{\rm loc}=\frac{\eta v_j+b_{j,-}}{v_j+a_j}.
	\label{eq:local_parameters}
\end{equation}
The shifts at the two interval endpoints enter through $\eta_j^{\rm loc}v_j^{\rm loc}=\eta v_j+b_{j,-}$ and $(1-\eta_j^{\rm loc})v_j^{\rm loc}=(1-\eta)v_j+b_{j,+}$, respectively. The local parameters collect the leading constant shifts in the Green function at fixed asymptotic holonomy. For $\SU(2)$, the two cyclic neighbors coincide and give a single effective mass shift~\cite{Bruckmann2003}. For $\SU(3)$, we retain both shifts in the regional charge and probability of the zero mode.

For a neighboring constituent at distance $d$ in direction $\bm e$, the local Green function parameter satisfies
\begin{equation}
	\gamma_d(R,\bm n)=\operatorname{artanh}
	\frac{R}{d+|d\bm e-R\bm n|}
	=\frac12\int_0^R\frac{\dd s}{|d\bm e-s\bm n|},\qquad 0\le R<d.
	\label{eq:gamma_integral}
\end{equation}
For each sign, let $\gamma_\pm$ denote $\gamma_d(R,\bm n)$ in Eq.~\eqref{eq:gamma_integral} evaluated at $d=d_{j,\pm}$ with $\bm e=(\bm y_{j\pm1}-\bm y_j)/d_{j,\pm}$. At large constituent separation, the time integral of the diagonal Green function for $|Q|=1$ has the expansion~\cite{Bruckmann2003}
\begin{equation}
	\overline{\widehat f}_\alpha(\bm y_j+R\bm n)=
	\frac{2\pi}{R}
	\frac{\sinh(\eta v_jR+\gamma_-)\sinh((1-\eta)v_jR+\gamma_+)}
	{\sinh(v_jR+\gamma_-+\gamma_+)}+\mathcal{O}(e^{-\kappa D}).
	\label{eq:known_shifted_green}
\end{equation}
For $0\le s<d$, the spherical average of $|d\bm e-s\bm n|^{-1}$ is $1/d$. Eq.~\eqref{eq:gamma_integral} therefore gives $\langle\gamma_d\rangle_\Omega=R/(2d)$ exactly. On the fixed radial interval, the angular deviation satisfies
\begin{equation}
	\delta\gamma_d=\gamma_d-\frac{R}{2d}=\mathcal O(D^{-2}),\qquad
	\langle\delta\gamma_d\rangle_\Omega=0.
	\label{eq:gamma_mean}
\end{equation}

The terms linear in $\delta\gamma_\pm=\gamma_\pm-Rb_{j,\pm}$ vanish upon spherical averaging, and the quadratic terms are $\mathcal O(D^{-4})$. Expanding the transfer matrix expression for $h$ and applying Eq.~\eqref{eq:exact_sphere_C} gives the regional charge. Expanding the Green function in Eq.~\eqref{eq:known_shifted_green} and applying Eq.~\eqref{eq:exact_sphere_P} gives the probability for the zero mode. The resulting estimates are

\begin{gather}
	C_j(R)=\frac{v_j^{\rm loc}}{2\pi}W(v_j^{\rm loc}R)+\mathcal{O}(D^{-4})+\mathcal{O}(e^{-\kappa D}),\label{eq:fourth_C}\\
	P_j(R,\alpha)=P_{\eta_j^{\rm loc}}(v_j^{\rm loc}R)+\mathcal{O}(D^{-4})+\mathcal{O}(e^{-\kappa D}).
	\label{eq:fourth_P}
\end{gather}
Here $\kappa>0$ and the sphere is centered at $\bm y_j$. Appendix~\ref{app:inverse_accuracy} derives these regional estimates and their bounds on radial derivatives from the Green function and transfer matrix above. For known holonomy and center, the leading charge correction determines the sum of inverse separations, while probabilities at phases away from the midpoint distinguish their difference. Angular dependence first enters the spherical probability at $\mathcal O(D^{-4})$.

\subsection{Regional charges and the limit of separated constituents}
\label{sec:charge_matching}
In the limit of widely separated constituents, the $j$th monopole carries topological charge $-\delta_j$ in our ASD convention~\cite{KvBn}. Since $C_j(R)$ integrates $p=-q$, the signed topological charge in the ball is $-C_j(R)$. At fixed $R$, Eq.~\eqref{eq:fourth_C} gives $C_j(R)\to\delta_jW(v_jR)$ as $D\to\infty$. To recover the full constituent charge, we let $R$ grow with $D$ while keeping the neighboring cores outside the ball.

Fix a constituent index $j$, a nondegenerate constituent shape, positive holonomy gaps, and a probe phase $\alpha\in(\xi_j,\xi_{j+1})$. Let $R_0>0$ and $0<c<1/2$ be fixed. Then there exist constants $\kappa>0$, $D_0>0$ and $K_1,\ldots,K_5>0$, independent of $D$ and $R$, such that, for all $D\ge D_0$ and $R_0\le R\le c\,d_j^{\min}$, the exact regional observables satisfy
\begin{equation}
\begin{aligned}
 C_j(R)
 &=\delta_j-\frac{1}{2\pi R}
   +\frac{a_j}{2\pi}+\mathcal R_j(R,D).
\end{aligned}
\label{eq:uniform_charge_matching}
\end{equation}
The remainder obeys
\begin{equation}
\begin{aligned}
 |\mathcal R_j(R,D)|
 &\le K_1R^3D^{-4}
   +K_2R^2e^{-2v_jR}+K_3e^{-\kappa D}.
\end{aligned}
\label{eq:uniform_charge_remainder}
\end{equation}
For the probability of the zero mode, we have
\begin{equation}
\begin{aligned}
 0\le 1-P_j(R,\alpha)
 &\le K_4(1+R)e^{-2m_\alpha R}+K_5e^{-\kappa D}.
\end{aligned}
\label{eq:uniform_probability_matching}
\end{equation}
The constants may depend on the fixed shape, holonomy gaps,
probe phase, $R_0$ and $c$.

Appendix~\ref{app:charge_matching} gives the proof. For any $R_j(D)\to\infty$ with $R_j\le c\,d_j^{\min}$, one has $a_j=\mathcal O(D^{-1})$ and $R_j^3D^{-4}=\mathcal O(D^{-1})$, hence $C_j(R_j)\to\delta_j$ and $P_j(R_j,\alpha)\to1$. Thus the signed charge in the ball tends to $-\delta_j$ even when $R_j$ is proportional to $D$ within the stated range. At that scale, $R_j^3D^{-4}$ in the remainder bound is of the same order as $1/R_j$ and $a_j$, so the coefficient of the full $D^{-1}$ correction cannot be determined from this bound alone.

For three disjoint balls, let $C_{\rm ext}$ denote the integral of $p=-q$ over their exterior and one temporal period. Positivity of $p$ and total topological charge $-1$ give
\begin{equation}
	C_{\rm ext}=1-\sum_{j=1}^3C_j(R_j)
	=\sum_{j=1}^3\left[\frac1{2\pi R_j}-\frac{a_j}{2\pi}-\mathcal R_j(R_j,D)\right]\ge0.
	\label{eq:exterior_charge_matching}
\end{equation}

The $1/R_j$ tails and $\mathcal O(D^{-1})$ contributions from neighboring constituents quantify the difference between regional and constituent charges. This decomposition concerns the invariant density, without assigning separate physical charges to $\Bcal_R$ and $\Mcal_R$. Growing regions recover constituent charges; observables at fixed core radii retain the parameter dependence used for reconstruction.

\subsection{Spatial moments and neighbor directions}

We define the dimensionless first spatial moment of the density of the zero mode, integrated over time and over the ball $B_R(\bm c)$ by
\begin{equation}
	\bm M_\alpha(R;\bm c)=\frac1R\int_{B_R(\bm c)}
	(\bm x-\bm c)\overline\rho_\alpha(\bm x)\dd^3x.
	\label{eq:moment_definition}
\end{equation}
The probability in the same ball is $P_\alpha(R;\bm c)=\int_{B_R(\bm c)}\overline\rho_\alpha(\bm x)\dd^3x$, so $P_\alpha(R;\bm y_j)=P_j(R,\alpha)$. Using $\overline\rho_\alpha=-\nabla^2\overline{\widehat f}_\alpha/(4\pi^2)$ and integration by parts gives
\begin{equation}
	\bm M_\alpha=-\frac R\pi
	\left\langle\bm n\left(R\partial_R\overline{\widehat f}_\alpha
	-\overline{\widehat f}_\alpha\right)\right\rangle_\Omega.
	\label{eq:moment_flux}
\end{equation}

At fixed constituent positions and a fixed interior probe phase, the Green function for $|Q|=1$ in the far field is $\pi/|\bm x-\bm y_j|$ up to exponentially decaying terms~\cite{Bruckmann2003}. Their first radial derivatives also decay exponentially, as follows from Eq.~\eqref{eq:exact_fbar}. On writing $\bm x=\bm c+R\bm n$, the dipole term is $\pi\bm n\cdot(\bm y_j-\bm c)/R^2$. Substitution into Eq.~\eqref{eq:moment_flux}, using $\langle n_i n_k\rangle_\Omega=\delta_{ik}/3$, gives $R\bm M_\alpha\to\bm y_j-\bm c$. Since $P_\alpha\to1$, the centroid over all space is $\bm y_j$. The centroid inside a finite sphere $\bm c+R\bm M_\alpha/P_\alpha$ generally differs from $\bm y_j$ because of truncation and neighboring fields, and approaches it as $R\to\infty$.

Let $\bm e_\pm$ be the unit vectors from $\bm y_j$ toward $\bm y_{j\pm1}$, and set $\bm u_\pm:=\bm e_\pm/d_{j,\pm}^{\,2}$. Denote the spherical means of the two arguments in the numerator of  Eq.~\eqref{eq:known_shifted_green} by $L$ and $N$, respectively. The dimensionless kernel is
\begin{equation}
 \mathcal F(L,N)
 =\frac{2\sinh L\,\sinh N}{\sinh(L+N)},
 \label{eq:local_green_kernel}
\end{equation}
where $L=(\eta v_j+b_{j,-})R$ and $N=((1-\eta)v_j+b_{j,+})R.$

The coefficients $b_{j,\pm}$ determine the spherical means $\langle\gamma_\pm\rangle_\Omega=Rb_{j,\pm}$, while $\bm u_\pm$ determine the leading dipole corrections $(R^2/4)\,\bm n\cdot\bm u_\pm$. For the kernel $\mathcal F$ defined in Eq.~\eqref{eq:local_green_kernel}, write $\mathcal F_L=\partial_L\mathcal F$ and $\mathcal F_N=\partial_N\mathcal F$. Using these derivatives, define
\begin{equation}
	G^-_\eta(R)=-\frac{R^3}{12}\frac\dd{\dd R}\mathcal F_L(L,N),\qquad
	G^+_\eta(R)=-\frac{R^3}{12}\frac\dd{\dd R}\mathcal F_N(L,N).
	\label{eq:moment_kernels}
\end{equation}

We take radial derivatives at fixed $v_j$, $\eta$ and $b_{j,\pm}$. For a fixed target interval, write $\bm M_\eta(R;\bm c):=\bm M_{\xi_j+\eta\delta_j}(R;\bm c)$. Under the assumptions on the fixed window above,
\begin{equation}
	\bm M_\eta(R;\bm y_j)
	=G^-_\eta(R)\bm u_-+G^+_\eta(R)\bm u_+
	+\mathcal{O}(D^{-5})+\mathcal{O}(e^{-\kappa D}).
	\label{eq:moment_fifth}
\end{equation}
The leading moment is $\mathcal{O}(D^{-2})$. Retaining the local parameters gives the remainder of fifth order; evaluating $G^\pm$ at isolated parameters instead generally leaves an $\mathcal{O}(D^{-3})$ remainder.

The moment selects angular momentum $\ell=1$. Quadratic products of two dipole corrections are even and vanish in this projection. The first nonlinear contribution couples the $\ell=1$ and $\ell=2$ terms and is of order $D^{-5}$. Appendix~\ref{app:angular} gives the derivation.

\section{Local inversion and errors for constituent parameters}
\label{sec:inverse_stability}
Throughout this section, we use the fixed windows and positive phase margins of section~\ref{sec:resolution}. Reconstruction to first order requires an observable Jacobian of full column rank; its inverse response controls truncation and measurement errors.

\subsection{Local inversion of adjacent separations}

Assume that the center and interval endpoints $\xi_j,\xi_{j+1}$ are known, fixing $v_j$ and the midpoint of the reflected probe phases. With $a=b_{j,-}+b_{j,+}$ and $\Delta b=b_{j,-}-b_{j,+}$, define
\begin{equation}
	\mathcal A_j(R,\eta)=P_j(R,\xi_j+\eta\delta_j)
	-P_j(R,\xi_j+(1-\eta)\delta_j),\qquad 0<\eta<1/2.
	\label{eq:phase_odd_def}
\end{equation}
For the two probe phases in Eq.~\eqref{eq:phase_odd_def}, the local phase parameters in Eq.~\eqref{eq:local_parameters} are
\begin{equation*}
\eta_*^+=\frac{\eta v_j+(a+\Delta b)/2}{v_j+a},\qquad
\eta_*^-=\frac{(1-\eta)v_j+(a+\Delta b)/2}{v_j+a}.
\end{equation*}
Both profiles have the same radial argument $(v_j+a)R$. By the symmetry $P_\eta=P_{1-\eta}$, their difference compares $\eta_*^+$ with $1-\eta_*^-$, whose difference is $\Delta b/(v_j+a)$. The common radial shift therefore cancels to first order. Setting $x=v_jR$ and expanding Eqs.~\eqref{eq:fourth_C} and \eqref{eq:fourth_P} gives
\begin{equation}
	\begin{aligned}
		C_j(R)-\delta_jW(x)&=c_a(x)\,a+\mathcal O(D^{-2})+\mathcal O(e^{-\kappa D}),\\
		\mathcal A_j(R,\eta)&=\frac{B_\eta(x)}{v_j}\,\Delta b+\mathcal O(D^{-2})+\mathcal O(e^{-\kappa D}),
	\end{aligned}
	\label{eq:phase_odd}
\end{equation}
where $c_a(x)=[W(x)+xW^{\prime}(x)]/(2\pi)>0$ and $B_\eta(x)=\partial_\eta P_\eta(x)$. If both coefficients stay bounded away from zero on the fixed window, linear inversion has truncation errors $\mathcal O(D^{-2})$ in $a,\Delta b$, or $\mathcal O(D^{-1})$ in relative distances. Absolute measurement bounds $\sigma_C,\sigma_{\mathcal A}$ add errors at most $\sigma_C/|c_a|$ and $v_j\sigma_{\mathcal A}/|B_\eta|$, respectively. Since $\mathcal A_j=B_\eta=0$ at $\eta=1/2$, probes near the midpoint amplify errors in $\Delta b$.

For observable accuracy of fourth order, retain the full local profiles with $a>|\Delta b|$: write $C_*(a)$ for Eq.~\eqref{eq:fourth_C} and $P_*^\pm(a,\Delta b)$ for Eq.~\eqref{eq:fourth_P} at $\eta_*^\pm$. Hats denote inferred parameters, obtained from
\begin{equation}
	\begin{gathered}
		C_*(\widehat a)=C_j,\\
		P_*^+(\widehat a,{\widehat{\Delta b}})-P_*^-(\widehat a,{\widehat{\Delta b}})=\mathcal A_j.
		\label{eq:nonlinear_inverse}
	\end{gathered}
\end{equation}

The distances are $\widehat d_{j,\pm}=(\widehat a\mp\widehat{\Delta b})^{-1}$, with $\widehat a>|\widehat{\Delta b}|$. For $x>0$, $0<\eta<1/2$, and $c=1-2\eta$, the inequality $\tanh(cx)>c\tanh x$ gives $B_\eta>0$. The Jacobian $J=\partial(C_*,P_*^+-P_*^-)/\partial(a,\Delta b)$ satisfies $\det J=c_aB_\eta/v_j+\mathcal O(D^{-1})$. Thus $J^{-1}$ is uniformly bounded on compact windows in $R>0$, $0<\eta<1/2$ for sufficiently large $D$, and the remainders of fourth order give
\begin{equation*}
\widehat a-a=\mathcal O(D^{-4}),\qquad
\widehat{\Delta b}-\Delta b=\mathcal O(D^{-4}).
\end{equation*}
Taking reciprocals of $a\mp\Delta b=d_{j,\pm}^{-1}\asymp D^{-1}$ yields
\begin{equation}
	\widehat d_{j,\pm}/d_{j,\pm}=1+\mathcal O(D^{-3}). \label{eq:inverse_order}
\end{equation}
Here $\asymp$ denotes upper and lower bounds by positive multiples independent of $D$. Eq.~\eqref{eq:inverse_order} describes noiseless local inversion.

\subsection{Joint reconstruction of center, geometry and holonomy}
\label{sec:angular}\label{sec:joint}

Write $P_*^\eta(R)=\mathcal F-R\,\dd\mathcal F/\dd R$. For a sampling center $\bm c=\bm y_j+\bm h$, the moment response to displacement is governed by
\begin{equation}
	S_\eta(R)=\frac13\frac\dd{\dd R}P_*^\eta(R)-\frac{P_*^\eta(R)}R. \label{eq:moment_center_kernel}
\end{equation}
The translation expansion yields
\begin{equation}
	\bm M_\eta(R;\bm c)=S_\eta(R)\bm h+
	G^-_\eta(R)\bm u_-+G^+_\eta(R)\bm u_++\bm E,
	\label{eq:moment_center_model}
\end{equation}
Here $\bm E=\mathcal O(D^{-5})+\mathcal O(|\bm h|D^{-2})+\mathcal O(|\bm h|^2)$, plus exponentially small terms. Appendix~\ref{app:angular} derives the translation identities; for an isolated radial profile, symmetry makes the charge and probability displacement errors quadratic.

At one radius, two reflected phases give only two equations for each component of $(\bm h,\bm u_-,\bm u_+)$. With isolated coefficients $g_\pm=G^\pm_\eta(R)|_{b_{j,\pm}=0}$, the rows are $(S_\eta,g_-,g_+)$ and $(S_\eta,g_+,g_-)$. If $g_-+g_+\ne0$, any small vector $\bm q$ generates the null variation
\begin{equation}
	\delta\bm h=\bm q,\qquad
	\delta\bm u_- =\delta\bm u_+=-\frac{S_\eta}{g_-+g_+}\bm q
	\label{eq:single_radius_null}
\end{equation}
without changing either moment. Even with known distances, $\bm q$ perpendicular to both neighbor directions preserves their vector norms to first order, leaving this center displacement undetermined in the linearized model with isolated coefficients.

Sampling at two radii for each of two probe phases gives four rows $\mathsf H_s=(S_s,G_s^-,G_s^+)$. The design matrix for the stacked moments is $\mathsf H\otimes\Id_3$. Full column rank permits local recovery of $(h,u_-,u_+)$. For covariance $\Sigma_M$, assess the singular values after whitening by $\Sigma_M^{-1/2}$. Section~\ref{sec:noisy_fits} includes coefficient uncertainty in the joint covariance.

The center update is $\bm c-\widehat{\bm h}$. A single update retains the offset remainder in Eq.~\eqref{eq:moment_center_model}. The coupled solution below gives local center accuracy of fifth order. This does not establish convergence from arbitrary centers.

For unknown holonomy, fix the lift of the interval containing both probes and a reference phase $\alpha_0$. Combine its endpoints and the neighboring fields into effective inverse lengths
\begin{equation}
	\mu_-=2\pi(\alpha_0-\xi_j)+b_{j,-},\qquad
	\mu_+=2\pi(\xi_{j+1}-\alpha_0)+b_{j,+}.
	\label{eq:joint_mu}
\end{equation}
At the absolute probe phase $\alpha$, the two parameters of the local Green function are
\begin{equation}
	L_\alpha=[\mu_-+2\pi(\alpha-\alpha_0)]R,\qquad
	N_\alpha=[\mu_+-2\pi(\alpha-\alpha_0)]R.
	\label{eq:joint_LN}
\end{equation}
The two inverse lengths must remain positive and bounded away from zero in the observation window. Then $P_*=(1-R\partial_R)\mathcal F(L_\alpha,N_\alpha)$, while the charge profile depends only on $V=\mu_-+\mu_+=v_j+a_j$.

Consequently, within this local approximation, the changes
\begin{equation}
	\delta\xi_j=\epsilon_-,\quad \delta b_{j,-}=2\pi\epsilon_-,\qquad
	\delta\xi_{j+1}=\epsilon_+,\quad \delta b_{j,+}=-2\pi\epsilon_+
	\label{eq:joint_scalar_null}
\end{equation}
leave all retained spherical profiles unchanged in the fixed window, subject to positivity. This physical parameter degeneracy is distinct from the gauge dependence of $\Bcal_R$; section~\ref{sec:scalar_fourth} gives the rank and precision conditions for resolving it at fourth order.

At fixed interval midpoint, an error $\delta v$ in prescribed holonomy is absorbed by $b_{j,\pm}\mapsto b_{j,\pm}-\delta v/2$ in the local probability. The resulting relative distance bias is $\delta v\,d_{j,\pm}$ to first order, for $|\delta v|d_{j,\pm}\ll1$. Under the rank conditions below, spatial moments determine the gradients $\bm u_\pm$ locally. The distances are recovered from
\begin{equation}
	\widehat d_{j,\pm}=|\widehat{\bm u}_\pm|^{-1/2}.
	\label{eq:joint_geometry}
\end{equation}

With $\widehat b_{j,\pm}=1/(2\widehat d_{j,\pm})$, the effective inverse lengths give the interval endpoints,
\begin{equation}
	\widehat\xi_j=\alpha_0-\frac{\widehat\mu_--\widehat b_{j,-}}{2\pi},\qquad
	\widehat\xi_{j+1}=\alpha_0+\frac{\widehat\mu_+-\widehat b_{j,+}}{2\pi}.
	\label{eq:joint_edges}
\end{equation}

The directions are $\widehat{\bm e}_\pm=\widehat{\bm u}_\pm/|\widehat{\bm u}_\pm|$, and the inferred constituent charge $\widehat Q_j=-(\widehat\xi_{j+1}-\widehat\xi_j)$ need not equal $-C_j(R)$. Tracelessness fixes the third phase; for the cyclic interval use $\xi_1=\xi_4-1$. All recovered gaps must be positive.

For joint reconstruction, we use two probabilities at one radius and four vector moments at two radii. Let $\bm\phi=(\mu_-,\mu_+)$, stack the exact data as $\bm p(\bm c),\bm m(\bm c)$, and set
\begin{equation*}
\bm m_*=(\bm G_-\otimes\Id_3)\bm u_-+(\bm G_+\otimes\Id_3)\bm u_+.
\end{equation*}
For fixed positive definite weights $\mathsf W$ independent of $D$, the vanishing center update and the moment normal equations give
\begin{equation}
	\bm F=
	\begin{pmatrix}
		\bm p(\bm c)-\bm p_*(\bm\phi)\\
		(\mathsf H^T\mathsf W\otimes\Id_3)
		[\bm m(\bm c)-\bm m_*(\bm\phi,\bm u_-,\bm u_+)]
	\end{pmatrix}=0.
	\label{eq:joint_equations}
\end{equation}
There are two probability equations and nine moment normal equations for $\bm\theta_{\rm loc}=(\bm\phi,\bm c,\bm u_-,\bm u_+)$: two inverse lengths, three center coordinates and six gradient components. With $\mathsf H\in\mathbb R^{4\times3}$ and $\mathsf W\in\mathbb R^{4\times4}$, the moment projection maps twelve residuals to nine equations. At the true parameters, scalar and moment residuals are $\mathcal O(D^{-4})$ and $\mathcal O(D^{-5})$; their coupled dependence on center and scalar parameters starts at $\mathcal O(D^{-2})$. With $\mathsf A=\partial\bm p_*/\partial\bm\phi$, the Jacobian is
\begin{equation}
	\mathsf J_F=
	\begin{pmatrix}-\mathsf A+o(1)&\mathcal{O}(D^{-2})\\
		\mathcal{O}(D^{-2})&\mathsf K+o(1)\end{pmatrix},
	\label{eq:joint_jacobian}
\end{equation}
where $\mathsf K=[\mathsf H^T\mathsf W\mathsf H\operatorname{diag}(1,-1,-1)]\otimes\Id_3$. If $\det\mathsf A\ne0$, $\mathsf H$ has full column rank, and $\mathsf A^{-1},\mathsf K^{-1}$ are uniformly bounded on the fixed window, so is $\mathsf J_F^{-1}$. The translation identities in Appendix~\ref{app:angular} give a local Lipschitz bound independent of $D$. Local inversion then gives an $\mathcal O(D^{-4})$ correction with nonlinear remainder $\mathcal O(D^{-8})$. Its scalar contribution to the moment equations is only $\mathcal O(D^{-6})$, leaving center and gradient errors of fifth order.

Without observational noise, the branch satisfies
\begin{align}
	\widehat\mu_\pm-\mu_\pm&=\mathcal{O}(D^{-4}),&
	\widehat{\bm y}_j-\bm y_j&=\mathcal{O}(D^{-5}),&
	\widehat{\bm u}_\pm-\bm u_\pm&=\mathcal{O}(D^{-5}),\label{eq:joint_primary_orders}\\
	\frac{\widehat d_{j,\pm}}{d_{j,\pm}}-1&=\mathcal{O}(D^{-3}),&
	\widehat{\bm e}_\pm-\bm e_\pm&=\mathcal{O}(D^{-3}),&
	\widehat\xi_k-\xi_k&=\mathcal{O}(D^{-4}).
	\label{eq:joint_physical_orders}
\end{align}
The phase errors are absolute in the fixed traceless lift, which determines the third phase and extends the estimate to $k=1,2,3$. The error estimate $\|\delta\bm u_\pm\|=\mathcal O(D^{-5})$ is smaller than $\|\bm u_\pm\|\asymp D^{-2}$ for sufficiently large $D$. The recovered gradients therefore remain nonzero, and the mappings to distances and directions are regular on this local branch. In particular, $|\delta b_\pm|=\mathcal O(D\|\delta\bm u_\pm\|)$.

\subsection{Resolving the scalar degeneracy at fourth order}
\label{sec:scalar_fourth}
To resolve Eq.~\eqref{eq:joint_scalar_null}, take the center as known and set $d_\pm=d_{j,\pm}$, $\chi=\bm e_-\cdot\bm e_+$. At fixed absolute phase, let $H_{ab}=\partial_a\partial_b\mathcal F(L_\alpha,N_\alpha)$ with the full local arguments in Eq.~\eqref{eq:joint_LN}. The leading angular correction gives
\begin{equation}
	\begin{aligned}
		P_j(R,\alpha)={}&P_*(R,\alpha)
		+(1-R\partial_R)\frac{R^4}{96}
		\left[\frac{H_{11}}{d_-^4}
		+\frac{2H_{12}\chi}{d_-^2d_+^2}
		+\frac{H_{22}}{d_+^4}\right]+\mathcal{O}(D^{-6})+\mathcal{O}(e^{-\kappa D}).
	\end{aligned}
	\label{eq:angular_information}
\end{equation}
The radial derivative holds phases, $\mu_\pm$ and geometry fixed. Appendix~\ref{app:inverse_accuracy} bounds the differentiated remainder by $\mathcal O(D^{-6})$; evaluating the Hessian at isolated arguments instead leaves $\mathcal O(D^{-5})$.

The correction depends on three rotational invariants,
\begin{equation}
	\bm\omega=\left(d_-^{-4},\frac{\chi}{d_-^2d_+^2},d_+^{-4}\right),
	\qquad \omega_1,\omega_3>0,\quad \omega_2^2<\omega_1\omega_3.
	\label{eq:scalar_features}
\end{equation}
These give $d_-=\omega_1^{-1/4}$, $d_+=\omega_3^{-1/4}$ and $\chi=\omega_2/\sqrt{\omega_1\omega_3}$, resolving geometry at fixed $\mu_\pm$ up to a common rotation, which spherical data cannot distinguish.

For fixed radii and phases, write $\bm p^{(4)}=\bm p_*+\mathsf A_4\bm\omega$, with rows $(1-R\partial_R)R^4(H_{11},2H_{12},H_{22})/96$. For a nominal inverse length $v_0$, set $\mathsf B_\mu=\partial\bm p_*/\partial(\bm\mu/v_0)$. A fixed positive definite covariance shape $\Sigma_0$ defines $\widetilde{\mathsf B}=\Sigma_0^{-1/2}\mathsf B_\mu$ and $\widetilde{\mathsf A}=\Sigma_0^{-1/2}\mathsf A_4$. Let $\Pi_\perp$ project orthogonally off the columns of $\widetilde{\mathsf B}$, removing changes absorbed by $\mu_\pm$. Subscripts $\infty$ denote limits as $D\to\infty$; $\Pi_{\perp,\infty}$ projects off the limiting columns. Sufficient conditions are
\begin{equation}
	\operatorname{rank}\widetilde{\mathsf B}_\infty=2,\qquad
	\operatorname{rank}(\Pi_{\perp,\infty}\widetilde{\mathsf A}_\infty)=3.
	\label{eq:scalar_rank}
\end{equation}

For finite noncollinear separations, the map in Eq.~\eqref{eq:scalar_features} is smooth. Under Eq.~\eqref{eq:scalar_rank}, the full probability map has rank five for sufficiently large $D$: omitted derivatives in logarithmic distances and $\chi$ are $\mathcal O(D^{-6})$, below the $D^{-4}$ response. The center and orientation are held fixed.

We parameterize the geometry by $\bm\gamma=(\log(v_0d_-),\log(v_0d_+),\chi)$ and assume Gaussian errors with zero mean and covariance $\Sigma_P=\sigma_P^2\Sigma_0$, where $\sigma_P$ is the noise scale. Since $\partial\bm\omega/\partial\bm\gamma$ is $D^{-4}$ times a nonsingular matrix determined by the fixed shape, the profiled response satisfies
\begin{gather}
	\mathsf J_{\gamma\mid\mu}=\Pi_\perp\widetilde{\mathsf A}\frac{\partial\bm\omega}{\partial\bm\gamma}+\mathcal{O}(D^{-6}),\label{eq:profiled_geometry_response}\\[3pt]
	\sigma_{\min}(\mathsf J_{\gamma\mid\mu})\asymp D^{-4}.\label{eq:profiled_geometry_singular}
\end{gather}
The bounds in Eq.~\eqref{eq:profiled_geometry_singular} hold under the limiting rank condition. The Gaussian Fisher relation $\mathsf I_{\gamma\mid\mu}=\sigma_P^{-2}\mathsf J_{\gamma\mid\mu}^{T}\mathsf J_{\gamma\mid\mu}$~\cite{Heavens2000} gives  $\lambda_{\min}(\mathsf I_{\gamma\mid\mu})\asymp\sigma_P^{-2}D^{-8}$. Let $\delta\bm\gamma_{\rm lin}$ denote the geometric error obtained by linearized least squares. Projection and inversion amplify the $\mathcal O(D^{-6})$ residual of the probability model and the noise by $\mathcal O(D^4)$, yielding
\begin{equation}
	\mathcal E_{\gamma,\mathrm{lin}}
	:=\left(\mathbb E\|\delta\bm\gamma_{\rm lin}\|^2\right)^{1/2}
	=\mathcal{O}(D^{-2})+\mathcal{O}(D^4\sigma_P).
	\label{eq:scalar_inverse_error}
\end{equation}

Nonlinear use requires $D^4\sigma_P\ll1$ and a fit within the local branch; stochastic effects of higher order are not controlled. The recovered distances determine $b_{j,\pm}$ and then the phases through Eq.~\eqref{eq:joint_edges}.

An unmodeled center offset $h_0=v_0|\bm c-\bm y_j|\ll1$ contributes deterministic probability errors $\mathcal O(D^{-2}h_0)$ from the angular density and $\mathcal O(h_0^2)$ from the radial profile. Applying the profiled inverse response in Eqs.~\eqref{eq:profiled_geometry_response}--\eqref{eq:profiled_geometry_singular} gives
\begin{equation}
	\mathcal E_{\gamma,\mathrm{lin}}
	\lesssim K_1D^{-2}+K_2D^4\sigma_P+K_3D^2h_0+K_4D^4h_0^2.
	\label{eq:scalar_center_error}
\end{equation}

Within the local regime, $h_0=o(D^{-2})$ makes the center contribution vanish, while $h_0=\mathcal O(D^{-4})$ keeps it at the intrinsic $D^{-2}$ bias scale. Special offset directions can give smaller effects. Joint moment fits propagate center uncertainty through the full response.

\subsection{Model bias and observational errors}
\label{sec:inference_errors}

For known holonomy and center, assume a uniformly bounded inverse Jacobian of $(C_*,P_*^+-P_*^-)$ with respect to $(a,\Delta b)$ on the fixed window. Let $|\delta C|\le\epsilon_C$, $|\delta P^\pm|\le\epsilon_P$, $\epsilon=\max(\epsilon_C,\epsilon_P)$, and $E_d=\max_{s\in\{-,+\}}|\widehat d_{j,s}/d_{j,s}-1|$. We propagate these absolute perturbation bounds through $d_{j,\pm}=(a\mp\Delta b)^{-1}$ and Eq.~\eqref{eq:inverse_order}, including the coupling of charge errors into $\Delta b$. For $D\epsilon\ll1$ on a local branch with positive distances, this gives
\begin{equation}
	E_d\lesssim K_{\rm sys}D^{-3}+K_{\rm noise}D\epsilon.
	\label{eq:inverse_balance}
\end{equation}
When both coefficients are nonzero, the two terms in this upper bound balance at  $D\sim\epsilon^{-1/4}$, with a prefactor that depends on the configuration. At a known center, write $\mathsf M=\mathsf K_M\mathsf U$, with rows $(G^-_s,G^+_s)$ in $\mathsf K_M$ and $\bm u_-^T,\bm u_+^T$ in $\mathsf U$. Let $\epsilon_M$ bound each perturbation of a measured vector moment. For uniformly nonsingular scalar and moment responses, including the dependence of $\mathsf K_M$ on $a,\Delta b$ gives
\begin{equation}
	\epsilon_{\rm direction}=\mathcal{O}(D^{-3})
	+\mathcal{O}(D^2\epsilon_M)+\mathcal{O}(\epsilon_C+\epsilon_P).
	\label{eq:angular_noise_order}
\end{equation}

The direction error is the norm of the difference of unit vectors. The last term follows from $\delta\mathsf K_M=\mathcal O(\epsilon_C+\epsilon_P)$ and vanishes for fixed coefficients. Joint fits include center uncertainty as in section~\ref{sec:angular}.

For unknown holonomy, Eq.~\eqref{eq:joint_jacobian} gives $\delta\bm\phi=\mathcal{O}(\epsilon_P)+\mathcal{O}(D^{-2}\epsilon_M)$ and $\delta\bm u_\pm=\mathcal{O}(\epsilon_M)+\mathcal{O}(D^{-2}\epsilon_P)$ for small observational perturbations. Since $|\bm u_\pm|=\mathcal{O}(D^{-2})$, including model bias gives
\begin{gather}
	\left|\frac{\delta d_\pm}{d_\pm}\right|+|\delta\bm e_\pm|
	\leq C_1D^{-3}+C_2\epsilon_P+C_3D^2\epsilon_M,\label{eq:free_geometry_noise}\\
	|\delta\xi_k|\leq C_4D^{-4}+C_5\epsilon_P+C_6D\epsilon_M.
	\label{eq:free_holonomy_noise}
\end{gather}

The constants depend on the fixed shape and window, and perturbations require $\epsilon_P\ll1$, $D^2\epsilon_M\ll1$. Table~\ref{tab:distance_error_scales} summarizes the three regimes of distance errors;  section~\ref{sec:noisy_joint} tests noisy center updates.

\begin{table}[htbp]\centering\small
	\caption{Local relative errors in the reconstructed distances under the stated rank conditions for small perturbations. Here $\epsilon=\max(\epsilon_C,\epsilon_P)$ and $\epsilon_M$ are perturbation bounds; $\sigma_P$ is a standard deviation. The final row gives linearized RMS scaling. Different noise specifications preclude a direct precision comparison.}\label{tab:distance_error_scales}
	\begin{tabularx}{\textwidth}{@{}cYcc@{}}\toprule
		Holonomy & Observables and center & Model bias & Observational error\\\midrule
		Known & $C,P^+,P^-$; known center & $\mathcal O(D^{-3})$ & $\mathcal O(D\epsilon)$\\[3pt]
		Fitted & Probabilities and moments; jointly fitted center & $\mathcal O(D^{-3})$ & $\mathcal O(\epsilon_P)+\mathcal O(D^2\epsilon_M)$\\[3pt]
		Fitted & Probabilities through fourth order; known center & $\mathcal O(D^{-2})$ & $\mathcal O(D^4\sigma_P)$\\\bottomrule
	\end{tabularx}
\end{table}

The perturbation bounds require neither Gaussianity nor independence; RMS errors and confidence regions also depend on the measurement covariance and the local linear approximation.

\section{Numerical tests and fitting errors}
\label{sec:benchmark}
Benchmark data are evaluated from the full KvBLL transfer matrices and Green function in section~\ref{sec:fullkvbll}, without using the local expansion being tested. We use the asymmetric family
\begin{equation}
	(\delta_1,\delta_2,\delta_3)=(0.2,0.3,0.5),\qquad
	(\bm y_1,\bm y_2,\bm y_3)=D\bigl((0,0,0),(1,0,0),(0.3,0.8,0)\bigr).
	\label{eq:study_family}
\end{equation}

The phase lifts are $\bm\xi=(-7/30,-1/30,4/15)$. Varying $D$ preserves holonomy, total charge and classical action. Probe scans change the fermion boundary condition only; no fermion determinant enters the background weight. Unless specified otherwise, the tests at fixed core radii use
\begin{equation}
	\begin{gathered}
		v_0=\frac{2\pi}5,\qquad R_1=\frac3{v_0},\qquad R_2=\frac5{v_0},\\
		\alpha_0=-\frac2{15},\qquad \alpha_1=-\frac{29}{150},\qquad \alpha_2=-\frac{11}{150}.
	\end{gathered}
	\label{eq:joint_design}
\end{equation}

Here $v_0$ fixes units while fitted $v_j$ remains free. For constituent 1, $\eta=5(\alpha+7/30)$ maps $(\alpha_0,\alpha_1,\alpha_2)$ to $(0.5,0.2,0.8)$; the localization scan also uses $\eta=0.05$ ($\alpha=-67/300$). Continuous regional integrals use spherical quadrature. The $24\times48$ to $40\times80$ refinement check in Appendix~\ref{app:numerical_details} uses radii capped at half the distance to the nearest neighbor for each constituent. The fixed observation radii in Eq.~\eqref{eq:joint_design} can exceed this cap at small separations. The appendix also gives the differentiation checks.

Tests at core radii and tests of center updates use truncated regional formulas. Density fits in section~\ref{sec:noisy_fits} retain the full $\gamma_\pm$ in Eq.~\eqref{eq:known_shifted_green}. These tests assess local approximations, not the analytically proved boundary results or global convergence from distant initializations.

\subsection{Regional charges and localization}
\begin{figure}[!htbp]\centering
	\includegraphics[width=\textwidth]{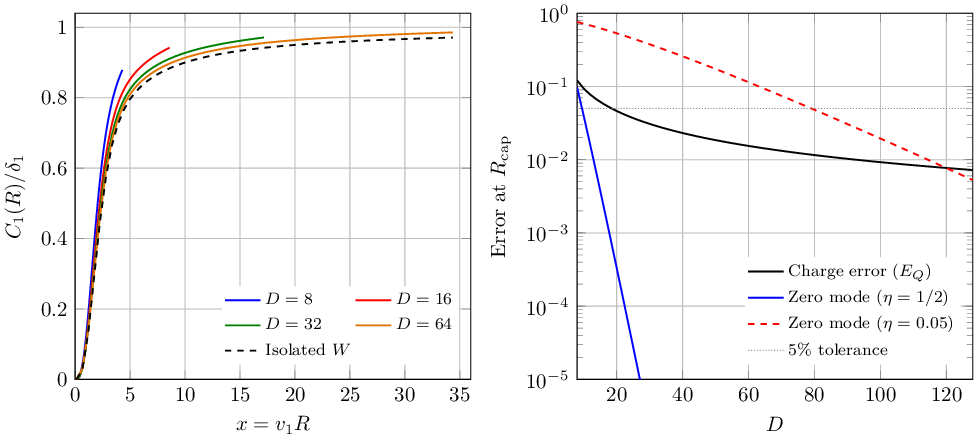}
	\caption{Regional charges and containment conditions for the full solution. Left: charge integrals up to the respective $R_{\rm cap}$. Right: relative charge error and omitted probabilities at $R_{\rm cap}$. The dotted line marks the $5\%$ tolerance.}\label{integrated-fig:full_window}
\end{figure}

For constituent 1, the neighbor distances are $D$ and $\sqrt{0.73}D$, with $0.73=0.3^2+0.8^2$. Set $R_{\rm cap}=d_1^{\min}/2=\sqrt{0.73}D/2$ as in Eq.~\eqref{integrated-eq:window} and find the smallest $R<R_{\rm cap}$ satisfying both $5\%$ tolerances using the exact integrals. Fig.~\ref{integrated-fig:full_window} shows that containment of the zero mode alone is insufficient: at $D=16$, the cap contains $99.76\%$ of the midpoint probability but only $94.22\%$ of the target charge.

The onset separations are $D_{\rm joint}\simeq18.505$ at $\eta=1/2$ and $79.071$ at $\eta=0.05$, versus isolated values $37.255$ and $88.367$. Neighboring charge fields dominate the midpoint shift. For the observed monotone integrals and strict cap, the window opens only above these thresholds.

At $v_1R=10$, $D=32$, correcting the charge by the isolated tail $1/(2\pi R)$ leaves relative error about $2.73339\%$; also subtracting $a_j/(2\pi)$ as in Eq.~\eqref{eq:uniform_charge_matching} reduces it to about $0.034705\%$. The exponential tail at fixed radius prevents a guarantee of vanishing or monotone error as $D\to\infty$.

For growing radii $R_j=\sqrt D/v_j$, the three spheres are disjoint at the tested $D\ge32$. Eq.~\eqref{eq:exterior_charge_matching} predicts $C_{\rm ext}\sim D^{-1/2}$ with a $D^{-1}$ neighbor correction. At $D=128,256,512$, $D^{5/2}\max_j|\mathcal R_j|=0.0624$--$0.0644$, consistent with the $R_j^3D^{-4}$ bound once the exponential tail is small. The omitted probability decreases faster than exterior charge.

\subsection{Asymptotic accuracy and local reconstruction}
\label{sec:noisy_joint}
\begin{figure}[!t]\centering
	\includegraphics[width=\textwidth]{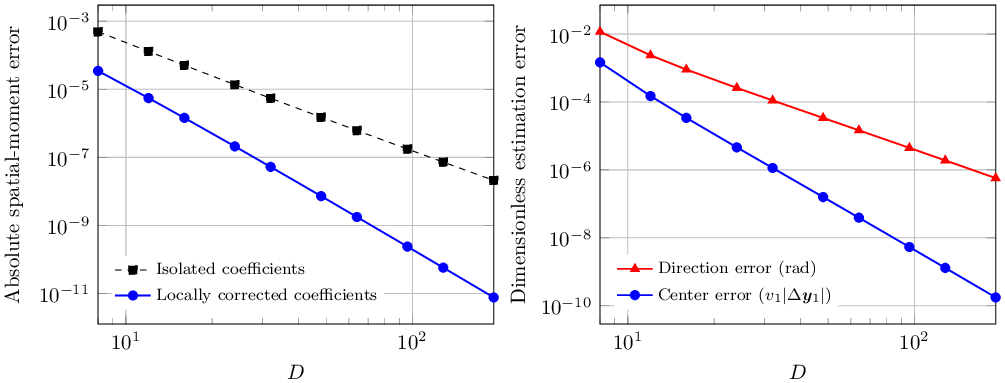}
	\caption{Tests using the full solution with known holonomy. Left: moment errors at $v_1R=3$, $\eta=0.2$, using isolated and locally corrected coefficients. Right: center and direction errors from two radii and reflected phases, initialized at $v_1\bm h=(0.06,-0.04,0.05)$. The moment, center and direction error orders follow from Eqs.~\eqref{eq:moment_fifth}, \eqref{eq:joint_primary_orders} and \eqref{eq:joint_physical_orders}, respectively.}\label{fig:angular_accuracy}
\end{figure}

Fig.~\ref{fig:angular_accuracy} tests moment accuracy and center direction recovery with known holonomy. For constituent 1 at $v_1R=3$, $\eta=0.2$, the scaled probability remainder $D^4[P_1-P_{\eta_1^{\rm loc}}((v_1+a_1)R)]$ is $1.36676$ at $D=256$, approaching the coefficient $1.38980$ from Eq.~\eqref{eq:angular_information}.

For the joint fit with unknown holonomy, the initial center offset is $v_0\bm h=(0.06,-0.04,0.05)$. For each spatial component, use parameters $(v_0h,u_-/v_0^2,u_+/v_0^2)$, so that the four dimensionless rows of the moment design matrix are
\begin{equation*}
\mathsf H_{{\rm dimless},s}
=\left(S_s/v_0,\;v_0^2G^-_s,\;v_0^2G^+_s\right).
\end{equation*}

Isolated responses with equal weights give $\det\mathsf A\simeq2.66794$ and $\sigma_{\min}(\mathsf H_{\rm dimless})\simeq0.0173094$, satisfying both rank conditions. These values use the stated dimensionless coordinates; correlated measurements require covariance whitening. Table~\ref{tab:joint_accuracy} reports joint recovery.

\begin{table}[!htb]\centering\small
	\caption{Noiseless local inversion with unknown holonomy. Distance and direction errors are the maxima over the two neighbors; phase errors are the maximum absolute errors of the two interval endpoints.}\label{tab:joint_accuracy}
	\begin{tabular}{@{}ccccc@{}}\toprule
		$D$ & $v_0|\widehat{\bm y}_1-\bm y_1|$ & Relative distance error (\%) & Directional error (degrees) & Thermal phase error\\\midrule
		16 & $1.373\times10^{-5}$ & 0.068640 & 0.020833 & $2.394\times10^{-6}$ \\
		32 & $8.206\times10^{-7}$ & 0.011730 & 0.004682 & $2.295\times10^{-7}$ \\
		64 & $3.404\times10^{-8}$ & 0.001702 & 0.000740 & $1.735\times10^{-8}$ \\
		128 & $1.219\times10^{-9}$ & 0.000229 & 0.000103 & $1.189\times10^{-9}$ \\
		\bottomrule
	\end{tabular}
\end{table}

In Table~\ref{tab:joint_accuracy}, successive values of $\log_2[E_d(D)/E_d(2D)]$ are $2.55$, $2.78$ and $2.89$, approaching the predicted third order. As an independent check, insert $\widehat\mu_-+\widehat\mu_+$ into Eq.~\eqref{eq:fourth_C} to predict the unfitted charge at the unused radius $R=4/v_0$. Its residual decreases from $3.81\times10^{-6}$ at $D=32$ to $1.45\times10^{-8}$ at $D=128$, consistent with $\mathcal O(D^{-4})$. Twelve additional noiseless tests with perturbed holonomy gaps and geometry at $D=32,64$ all converged from nearby centers; the largest relative distance error was $0.032\%$ (Appendix~\ref{app:numerical_details}).

\begin{figure}[!htb]\centering
	\includegraphics[width=\textwidth]{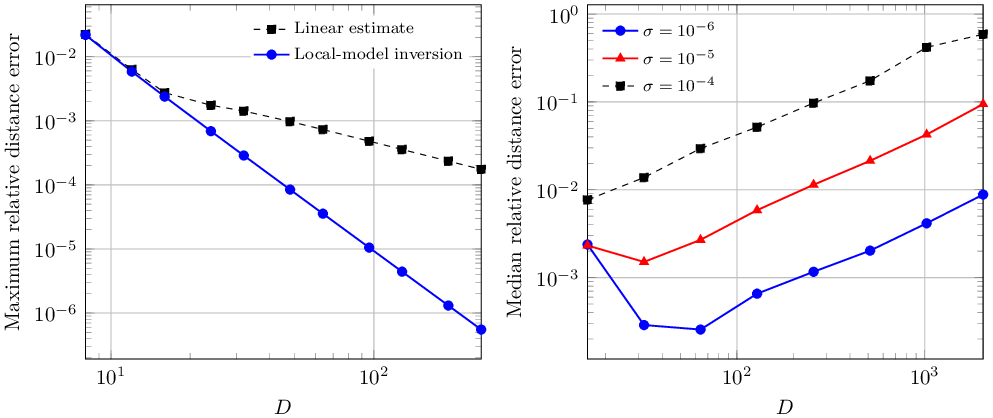}
	\caption{Errors in the inferred distances. Left: noiseless regional integrals from the full solution. Right: independent Gaussian errors of standard deviation $\sigma$ added to $C,P^+,P^-$. Each point uses 160 trials; those without an admissible solution with positive distances enter the quantiles with infinite error.}\label{fig:inverse_stability}
\end{figure}

With known center and holonomy, Fig.~\ref{fig:inverse_stability} shows the transition from truncation bias to noise amplification. At $D=2048$, $\sigma=10^{-4}$, 34 of 160 trials have no admissible local solution with positive distances.

Table~\ref{tab:noisy_joint} tests joint reconstruction with one smooth Gaussian error field held fixed throughout each center iteration, preserving correlations across overlapping spheres.  Appendix~\ref{app:numerical_details} specifies the model and stopping criteria.

\begin{table}[H]\centering\small
	\caption{Noisy joint reconstruction with a fixed error field in each trial. Root mean square errors (RMSEs) pool the two neighbors or interval endpoints for distances and phases, respectively; the center error is $v_0|\widehat{\bm y}_1-\bm y_1|$. All 200 trials per row converge within the prescribed local region from the same initial center offset $v_0\bm h=(0.06,-0.04,0.05)$.}
	\label{tab:noisy_joint}
	\begin{tabular}{@{}ccccc@{}}\toprule
		$D$ & $\sigma_P$ & Center RMSE & Distance RMSE (\%) & Phase RMSE\\\midrule
		32 & $10^{-6}$ & $2.98\times10^{-5}$ & 0.166 & $4.46\times10^{-6}$\\
		32 & $10^{-5}$ & $3.14\times10^{-4}$ & 1.752 & $4.74\times10^{-5}$\\
		64 & $10^{-6}$ & $2.88\times10^{-5}$ & 0.602 & $8.05\times10^{-6}$\\
		64 & $10^{-5}$ & $2.96\times10^{-4}$ & 6.218 & $8.46\times10^{-5}$\\\bottomrule
	\end{tabular}
\end{table}

At $\sigma_P=10^{-6}$, pooled standard deviations of logarithmic distances $0.00165,0.00600$ at $D=32,64$ agree with linear predictions $0.00166,0.00616$, despite growing geometric uncertainty. A second nearby seed in ten trials per setting finds the same local solutions.

Linear rescaling of Table~\ref{tab:noisy_joint} at $D=64$ places a $1\%$ target for the distance RMSE near $\sigma_P\simeq1.6\times10^{-6}$. This estimate applies to the specified joint fit, geometry and correlated error field; lattice use requires measured covariance and model bias. It is not a threshold for scalar reconstruction at fourth order.

\subsection{Scalar identifiability and resolution at finite precision}
\label{sec:scalar_tests}
To test Eq.~\eqref{eq:scalar_rank}, use the two radii in Eq.~\eqref{eq:joint_design} with five phase offsets $2\pi(\alpha-\alpha_0)/v_0$, taking values $-0.3,-0.15,0,0.15,0.3$. At fixed $\bm y_1$, differentiate the full probabilities in $(\mu_-/v_0,\mu_+/v_0,\bm\gamma)$ and profile the first two columns. The moment comparison fixes the $+$ neighbor on the $x$ axis and the $-$ neighbor in the $xy$ plane with positive $y$, measuring both components in the plane. We assume independent errors of unit variance to compare the response orders at this orientation. The two measurement schemes have different sampling costs.

\begin{table}[H]\centering\small
	\caption{Response of the full solution for the asymmetric family in Eq.~\eqref{eq:study_family}, with known center and the conditional orientation specified in the text. $r_4$ is the maximum probability residual after Eq.~\eqref{eq:angular_information}. The singular values refer to the geometric columns after profiling the two effective inverse lengths; $P$ uses ten probabilities. $P+M$ adds twenty moment components in the plane under the error model with unit variance. The columns compare response orders in $D$ at different observation counts.}\label{tab:scalar_identifiability}
	\begin{tabular}{@{}cccc@{}}\toprule
		$D$ & $r_4$ & $\sigma_{\min}^{P}$ & $\sigma_{\min}^{P+M}$\\\midrule
		16 & $1.5773\times10^{-6}$ & $4.6574\times10^{-7}$ & $4.3268\times10^{-3}$\\
		32 & $3.2278\times10^{-8}$ & $2.9079\times10^{-8}$ & $1.1582\times10^{-3}$\\
		64 & $5.7994\times10^{-10}$ & $1.7926\times10^{-9}$ & $2.9936\times10^{-4}$\\
		128 & $9.7305\times10^{-12}$ & $1.1083\times10^{-10}$ & $7.6080\times10^{-5}$\\\bottomrule
	\end{tabular}
\end{table}

The limiting design satisfies both ranks in Eq.~\eqref{eq:scalar_rank}, as checked in Appendix~\ref{app:numerical_details}. Table~\ref{tab:scalar_identifiability} is consistent with $\sigma_{\min}^{P}\propto D^{-4}$ and $\sigma_{\min}^{P+M}\propto D^{-2}$. At $D=128$, $D^6r_4=42.80$ approaches the coefficient $46.0025$ in Eq.~\eqref{eq:sixth_probability_remainder}. For the weakest scalar response at $D=128$, complex step differentiation in double precision and a stencil with five points give $\sigma_{\min}^{P}=1.10831\times10^{-10}$ and $1.10823\times10^{-10}$, respectively.

The same powers are consistent with an equilateral family having gaps $(1/3,1/3,1/3)$, $d_-=d_+=D$, $\chi=1/2$, and a nonsymmetric family with gaps $(0.1,0.25,0.65)$, $d_-=0.7D$, $d_+=\sqrt{1.01}D$, $\chi=-0.2/\sqrt{1.01}$. For both families, we choose $(R=3/v_1)$ and \(5/v_1\), with both radii smaller than the distance to the nearest neighbor. The absolute probe phases correspond to the reference values $\eta=(0.2,0.35,0.5,0.65,0.8)$.

Scalar fits use local starts and bounds $|\delta\mu_\pm|/v_0\le0.03$, $|\delta\log d_\pm|\le0.35$, $|\delta\chi|\le0.25$ about the generating parameters. For $D=64$--$192$, the angle dominates the error: $D^2(\widehat\chi-\chi)$ varies from $-445.3$ to $-464.3$, toward $-473.815$. At $D=16,32$, fits reach the angle bound and are excluded from the local error comparison: model discrepancy along a weak response can exhaust the search interval despite full rank of the exact map. Derivatives of the full solution at $v_0R=3$, $\eta=0.2$ also support the $\mathcal O(D^{-2})$ center response in Eq.~\eqref{eq:scalar_center_error}.

\subsection{Noisy density fits and regional compression}\label{sec:noisy_fits}

Let $\bm m_\rho(\bm\theta)$ model the density samples at two phases, with nine geometric parameters and two further thermal parameters for fitted holonomy. Assume additive Gaussian errors with zero mean and known positive definite covariance $\Sigma_\rho$ that is independent of the parameters. Fixed compression $\bm z=\mathsf T\bm y$ gives $\bm m_z=\mathsf T\bm m_\rho$ and $\Sigma_z=\mathsf T\Sigma_\rho\mathsf T^T$, preserving phase and radius correlations.

Both fits use identical samples, $\sigma_\rho=10^{-6}$, phase correlation $1/2$ at each voxel, the same local density model and fixed spheres, with holonomy either known or fitted. Appendix~\ref{app:numerical_details} gives weights, covariance and acceptance criteria.

\begin{table}[htbp]\centering\small
	\caption{Direct and regional fits to the same noisy voxel samples. The regional fit retains four probabilities and twelve moment components. Each row uses 200 trials with $\sigma_\rho=10^{-6}$. RMSEs are computed over both neighbors and all trials.  $\pm$ denotes Monte Carlo standard error. Coverage refers to the marginal $95\%$ local interval for each distance.}\label{tab:same_data_benchmark}
	\begin{tabular}{@{}cccccc@{}}\toprule
		$D$ & Holonomy & Data & \shortstack{Distance\\RMSE (\%)} & \shortstack{Direction\\RMSE (deg)} & \shortstack{Coverage\\(\%)}\\\midrule
		32 & Known & Density & $0.01149\pm0.00045$ & $0.697\pm0.032$ & 94.50 \\
		32 & Known & Regional & $0.01520\pm0.00056$ & $1.157\pm0.052$ & 94.25 \\
		32 & Fitted & Density & $0.63125\pm0.02659$ & $0.942\pm0.028$ & 94.50 \\
		32 & Fitted & Regional & $1.00161\pm0.03647$ & $1.605\pm0.048$ & 95.00 \\
		64 & Known & Density & $0.02189\pm0.00087$ & $3.184\pm0.150$ & 96.00 \\
		64 & Known & Regional & $0.02655\pm0.00089$ & $4.818\pm0.218$ & 97.25 \\
		64 & Fitted & Density & $2.68899\pm0.11426$ & $4.317\pm0.140$ & 95.75 \\
		64 & Fitted & Regional & $3.86747\pm0.17975$ & $6.413\pm0.206$ & 96.75 \\
		\bottomrule\end{tabular}
\end{table}

All 1600 fits pass convergence and boundary checks. Resampling whole trials preserves correlations between neighbors and methods; coverage errors are $0.80$--$1.25$ percentage points. Distance RMSE roughly doubles from $D=32$ to 64 for known holonomy and quadruples for fitted holonomy, consistent with propagation but insufficient to establish a power law. Model discrepancy is below the prescribed noise. The larger regional errors in Table~\ref{tab:same_data_benchmark} quantify compression loss for this design. At $D=64$, RMSEs of the fitted gaps are $0.0290\%$ (density) and $0.0410\%$ (regional), smaller than errors in distances determined by weaker gradients.

To assess model discrepancy at $D=4,5,6,8$, we fit exact noiseless densities with free holonomy and geometry in the same noise units, $\sigma_\rho=10^{-6}$. We retain the smallest converged residual among three local starts in the enlarged domain specified in Appendix~\ref{app:numerical_details}. Define $\Lambda_X=\|\Sigma_X^{-1/2}[\bm y_X-\bm m_X(\widehat{\bm\theta}_X)]\|^2$, $X=\rho,z$. Eleven fitted parameters leave $1824-11=1813$ density residual dimensions and $16-11=5$ regional dimensions. Table~\ref{tab:model_bias} reports this deterministic discrepancy in noise units alongside parameter deviations.
\begin{table}[H]\centering\small
	
	\caption{Fits without added noise at smaller separations. $\Lambda$ measures model discrepancy in the specified noise units. Distance deviations are the maximum relative deviations over the two neighbors.}\label{tab:model_bias}
	\begin{tabular}{@{}ccccc@{}}\toprule
		$D$ & $\Lambda_\rho$ & $\Lambda_z$ & \shortstack{Distance deviation (\%)\\Density fit} & \shortstack{Distance deviation (\%)\\Regional fit}\\\midrule
		4 & $4.245\times10^{5}$ & $7.886\times10^{2}$ & 0.522018 & 1.050598 \\
		5 & $2.546\times10^{3}$ & $1.555\times10^{2}$ & 0.113951 & 0.107274 \\
		6 & $4.689\times10^{0}$ & $1.798\times10^{-1}$ & 0.005624 & 0.017283 \\
		8 & $9.479\times10^{-7}$ & $9.032\times10^{-8}$ & 0.000007 & 0.000018 \\
		\bottomrule\end{tabular}
\end{table}

All fits converge without hitting bounds, but model discrepancy is important at $D=4,5$ and negligible at the stated noise scale for $D=8$. At $D=4$, the nearest neighbor is $4\sqrt{0.73}\simeq3.42$ from the target and about $3.43$ from the sampling center, inside $R_2\simeq3.98$. The sampled region thus exceeds the domain of Eq.~\eqref{eq:gamma_integral}. These fits diagnose model breakdown: small distance deviations do not establish profile accuracy. Identifying the parameter combinations that absorb the discrepancy requires a separate projection onto the whitened Jacobian.

\FloatBarrier
\section{Discussion and conclusions}
For the smooth, strictly periodic boundary potentials considered here, the spatial boundary term is integer valued in every boundary gauge if and only if the radial chromomagnetic flux vanishes pointwise. With nonzero flux, smooth interior extensions can realize any real value while preserving the regional charge. Singular representations require the inner boundary contribution. These results motivate the use of regional integrals of densities that are invariant under gauge transformations.

A ball of fixed radius misses part of the constituent charge even when the monopoles are widely separated. The constituent charge is recovered when the integration radius tends to infinity while remaining within the separation bound of section~\ref{sec:charge_matching}. At an interior probe phase the zero mode localizes more rapidly. Its probability can therefore be nearly saturated in a region that still misses an appreciable fraction of the charge.

Increasing the constituent separation improves the local profile around a given core while weakening its sensitivity to neighboring cores. With unknown holonomy, the leading spherical profiles combine interval endpoints and inverse distances. Under the stated rank conditions, the probability correction of fourth order resolves the two distances and their included angle at a known center. Spatial moments retain the neighbor directions and allow the center and holonomy to be fitted jointly. In the paired numerical tests, fitting regional observables yielded less precise estimates of neighbor distances and directions than fitting the sampled densities.

Our reconstruction results apply locally to a single classical $\SU(3)$ caloron with widely separated constituents, positive holonomy gaps and interior probe phases.  The tests use nearby initializations and prescribed noise covariances. Identifying the initial center and the appropriate phase interval from data remains a separate task. Lattice applications require measured covariances and checks of model discrepancy. The reliability of reconstruction for overlapping constituents and in the presence of quantum fluctuations remains open.

\begin{centering}
	\acknowledgments
\end{centering}

This research was supported by the National Natural Science Foundation of China (NSFC) under project No.~11335001 and the Zhejiang Provincial Natural Science Foundation of China under Grant No.~LQ23A050001.
\\

\FloatBarrier
\appendix
\renewcommand{\thesubsection}{\thesection.\arabic{subsection}}
\section{Correction at finite radius near the HS inner boundary}
\label{app:hs_proof}
We use the HS coefficients and singular gauge transformation in the magnetic gauge~\cite{NS2026}. Let $\alpha$ and $\gamma$ denote the coefficients, with the angular convention
$a_A=\ii[\alpha\partial_A n+\gamma n\times\partial_A n]
\cdot\bm\sigma$. Let $\varrho$ denote the spatial radius and set $\mu=2\pi/\beta$. For $m\in\ZZ$, the singular gauge transformation is
\begin{equation*}
 q_m(t,\varrho,n)
 =\exp[\ii m\vartheta(t,\varrho)n\cdot\bm\sigma],
\end{equation*}
where
\begin{equation*}
 \vartheta(t,\varrho)
 =\frac{\pi}{2}
 +\arctan\!\left[
   \tan\frac{\mu t}{2}\coth\frac{\mu\varrho}{2}
 \right].
\end{equation*}

Choose the continuous branch with $\vartheta(t+\beta,\varrho)=\vartheta(t,\varrho)+\pi$. Its temporal derivative is $\dot\vartheta=\mu\sinh(\mu\varrho)/[2(\cosh(\mu\varrho)-\cos(\mu t))]$. Then $\nu(q_m)=m$ and $\int_0^\beta\|\dot q_mq_m^{-1}\|_{\rm op}\dd t=\pi|m|$, so Eq.~\eqref{eq:inner_bound_assumption} holds. For $\kappa=\gamma-\alpha^2-\gamma^2$, the flux is $f=2\ii\kappa n\cdot\bm\sigma$, and the response formula gives
\begin{equation}
	\Bcal(a^{q_m}_{\varrho,\lambda})
	=\Bcal(a_{\varrho,\lambda})+m-\frac{4m}\pi\int_0^\beta\kappa\dot\vartheta\dd t.
\end{equation}

At fixed $\lambda>0$, expansion of the coefficients gives
$\kappa=\varrho^2K_0(t)+\mathcal O(\varrho^4)$, where
$L=\mu^2\lambda^2$ and
\begin{equation}
 K_0(t)
 =\frac{\mu^2L(L+8+4\cos\mu t)}
        {12(L+2-2\cos\mu t)^2}.
\end{equation}
In particular, $K_0(0)=\lambda^{-2}+\mu^2/12$.
The estimate $|K_0(t)-K_0(0)|\le C(1-\cos\mu t)$ and the integrals
\begin{equation*}
\int_0^\beta\dot\vartheta\dd t=\pi,\qquad
\int_0^\beta\dot\vartheta(1-\cos\mu t)\dd t=\pi(1-e^{-\mu\varrho})
\end{equation*}
give $\int\kappa\dot\vartheta\dd t=\pi K_0(0)\varrho^2+\mathcal{O}(\varrho^3)$. To see why $\Bcal(a_{\varrho,\lambda})=\mathcal{O}(\varrho^3)$, expand the smooth Cartesian potential as $A_i(t,\varrho n)=A_i(t,0)+\mathcal O(\varrho)$. In Eq.~\eqref{eq:B}, the antisymmetric angular factor at order $\varrho^2$ is $\epsilon_{ijk}n_k\sin\theta$, whose integral vanishes since $\int_{S^2}n_k\,\dd\Omega=0$. Thus the response on a small sphere with outward orientation is
\begin{equation}
	\Bcal(a^{q_m}_{\varepsilon,\lambda})
	=m-4m(\lambda^{-2}+\mu^2/12)\varepsilon^2+\mathcal{O}(\varepsilon^3).
	\label{eq:hs_sharp_inner}
\end{equation}

For fixed $m\ne0$, the nonzero coefficient shows that the $\mathcal{O}(\varepsilon^2)$ estimate in section~\ref{sec:response} cannot generally be improved to $o(\varepsilon^2)$. The actual orientation of the inner boundary reverses the sign of the whole expression.

\subsection{Central multiplier in the embedded BPS field}\label{app:embedded_completion}
Use the embedding $\jmath$ and $C=\ii\operatorname{diag}(1,1,-2)$ of section~\ref{sec:su3}.
For odd $m$, embedding $q_m$ directly does not give an $\SU(3)$ transformation periodic up to the center, since the endpoint multiplier is $\operatorname{diag}(-1,-1,1)\notin\ZZ_3$. Set  $d_m(t)=\exp[-m\pi t C/(3\beta)]$ and $\widehat q_m=\jmath(q_m)d_m$. Since $q_m(t+\beta)=(-1)^m q_m(t)$, the completed transformation satisfies
\begin{equation}
	\widehat q_m(t+\beta)=e^{2\pi\ii m/3}\widehat q_m(t). \label{eq:su3_center_completion}
\end{equation}
Since $d_m$ is spatially constant, commutes with the embedded block and satisfies $\tr[C\jmath_*(X)]=0$ for $X\in\mathfrak{su}(2)$, its temporal term contributes neither to the flux pairing nor to the winding integral.

Thus $\nu(\widehat q_m)=m$. For the embedded BPS field the inner boundary contributes $(\Bcal_{\rm in},\Mcal_{\rm in})=(-m,0)$, and the outer boundary contributes $(0,m-\beta v/(2\pi))$. Setting $v=\mu=2\pi/\beta$ recovers the BPS outer contribution $(0,m-1)$ found above. At $v=2\pi/(3\beta)$ the outer contribution is $(0,m-1/3)$, giving $Q=-1/3$ for the embedded monopole after the inner boundary contribution is included. For the BPS embedding, the term for a small sphere with outward orientation is
\begin{equation*}
\Bcal_\varepsilon^{\widehat q_m}
=mK(v\varepsilon)^2
=m-\frac{mv^2}{3}\varepsilon^2+\mathcal{O}(\varepsilon^4).
\end{equation*}

The $\lambda^{-2}$ term in Eq.~\eqref{eq:hs_sharp_inner} is specific to HS fields of finite size.

\section{Remainders for regional observables at finite separation}
\label{app:fullkvbll}
We derive the remainder estimates used in section~\ref{sec:resolution}, starting from the known Green function and transfer matrix. The expansions of spherical averages and moments use a fixed core window. Appendix~\ref{app:charge_matching} treats growing radii separately; the shape, positive gaps and interior probe phases remain fixed throughout.

Here $\Psi=\mathcal T-\cos(2\pi t)$ and $\mathcal T=\tfrac12\tr(\mathsf A_3\mathsf A_2\mathsf A_1)$. Write $r_j=|\bm x-\bm y_j|$, $d_j=|\bm y_j-\bm y_{j+1}|$ and $v_j=2\pi\delta_j$, with indices taken modulo 3. The transfer matrices are~\cite{KvBn}
\begin{equation*}
\mathsf A_j=\frac{1}{r_j}
\begin{pmatrix}r_j & d_j\\ 0 & r_{j+1}\end{pmatrix}
\begin{pmatrix}
	\cosh(v_jr_j) & \sinh(v_jr_j)\\
	\sinh(v_jr_j) & \cosh(v_jr_j)
\end{pmatrix},\qquad j=1,2,3.
\end{equation*}
Expressions for the observables at the constituent centers are understood by continuity. We convert the SD fields and phase conventions~\cite{Bruckmann2003} to our ASD conventions as follows:
\begin{equation*}
A_i(t,\bm x)=-[A_i^{\rm ref}(t,-\bm x)]^*,\qquad
A_4(t,\bm x)=[A_4^{\rm ref}(t,-\bm x)]^*.
\end{equation*}
Charge conjugation followed by spatial reflection gives $q(t,\bm x)=-q^{\rm ref}(t,-\bm x)$ and the same density of the zero mode at reflected points. The labels are $\xi_j=\mu_j$, $\alpha=z$ and $\bm y_j=-\bm y_j^{\rm ref}$, with consistent phase lifts. This relates solution conventions, not gauges of a fixed background.

Let $h=\operatorname{arcosh}\mathcal T$ and $\mathsf U_j=\mathsf A_{j-1}\mathsf A_{j-2}\mathsf A_j$. For $\xi_j<\alpha<\xi_{j+1}$, set $s_j=2\pi(\alpha-\xi_j)r_j$. The two auxiliary vectors are~\cite{ZeroMode}
\begin{equation*}
\bm v_j=\begin{pmatrix}\sinh s_j\\ \cosh s_j\end{pmatrix},
\qquad
\bm w_j=\begin{pmatrix}\cosh s_j\\ -\sinh s_j\end{pmatrix}.
\end{equation*}

\subsection{Spherical averages}
\label{app:inverse_accuracy}
With the neighbor directions $\bm e_\pm$ defined in section~\ref{sec:resolution}, the Legendre expansion of Eq.~\eqref{eq:gamma_integral} gives
\begin{equation}
	\gamma_d(R,\bm n)=\sum_{\ell=0}^\infty
	\frac{R^{\ell+1}}{2(\ell+1)d^{\ell+1}}P_\ell(\bm e\cdot\bm n),\qquad R<d.
	\label{eq:gamma_legendre}
\end{equation}

Since \(\langle P_\ell\rangle=0\) for \(\ell>0\), the spherical average equals exactly \(R/(2d)\). Using \(\langle P_\ell(\boldsymbol e\cdot\boldsymbol n)P_k(\boldsymbol e'\cdot\boldsymbol n)\rangle
=\delta_{\ell k}P_\ell(\boldsymbol e\cdot\boldsymbol e')/(2\ell+1)\), we obtain the exact covariance series and its leading term on the fixed core window,
\begin{equation}
	\begin{aligned}
		\left\langle\delta\gamma_d\delta\gamma_{d'}\right\rangle_\Omega
		&=\sum_{\ell=1}^\infty
		\frac{R^{2\ell+2}P_\ell(\bm e\cdot\bm e')}
		{4(\ell+1)^2(2\ell+1)d^{\ell+1}d'^{\ell+1}}\\[3pt]
		&=\frac{R^4\bm e\cdot\bm e'}{48d^2d'^2}+\mathcal{O}(D^{-6}).
	\end{aligned}
	\label{eq:gamma_cov}
\end{equation}

The Legendre series for $\delta\gamma$ and its required radial derivatives converge uniformly on the fixed compact radial interval; each has zero spherical average and is $\mathcal O(D^{-2})$. Expanding Eq.~\eqref{eq:known_shifted_green} about $\gamma_\pm=Rb_{j,\pm}$ removes the linear term of zero mean. The quadratic term and its radial derivative are $\mathcal O(D^{-4})$ uniformly on the fixed window of interior phases, proving Eq.~\eqref{eq:fourth_P}. For Eq.~\eqref{eq:angular_information}, evaluate $H_{ab}=\partial_a\partial_b\mathcal F$ at the full local arguments $(L_\alpha,N_\alpha)$. The averaged Taylor expansion is
\begin{equation*}
\langle\delta\mathcal F\rangle
=\tfrac12\sum_{a,b=1}^2H_{ab}
\langle\delta\gamma_a\delta\gamma_b\rangle+\mathcal{O}(D^{-6}).
\end{equation*}

The dipole covariance in Eq.~\eqref{eq:gamma_cov} gives the three coefficients of Eq.~\eqref{eq:angular_information}. Orthogonality removes the covariance between the dipole and quadrupole terms, so the next covariance is $\mathcal{O}(D^{-6})$. The cubic Taylor remainder is bounded by $\mathcal{O}(\langle|\delta\gamma|^3\rangle)=\mathcal{O}(D^{-6})$, which suffices here. Applying $1-R\partial_R$ preserves these orders. The fixed positive phase margins and compact core window also make these estimates uniform under derivatives with respect to the effective inverse lengths, logarithmic distances and $\chi$ on compact subsets of $(-1,1)$. This supplies the differentiated remainder used in the local rank argument. Using the isolated Hessian changes it by $\mathcal O(D^{-1})$, producing a $\mathcal O(D^{-5})$ error after multiplication by the dipole covariance. The full local Hessian is therefore required for the remainder of sixth order and Eq.~\eqref{eq:scalar_inverse_error}.

The leading residual of sixth order can also be specified. The spherical average of three dipoles vanishes by parity, leaving the $\ell=2$ covariance as its only contribution. If $P^{(4)}$ denotes the retained part of Eq.~\eqref{eq:angular_information} and $H^{(0)}$ is the Hessian at isolated arguments, then
\begin{equation}
	\begin{aligned}
		P_j-P^{(4)}={}&(1-R\partial_R)\frac{R^6}{360}
		\left[\frac{H^{(0)}_{11}}{d_-^6}
		+\frac{2H^{(0)}_{12}P_2(\chi)}{d_-^3d_+^3}
		+\frac{H^{(0)}_{22}}{d_+^6}\right]+\mathcal{O}(D^{-7})+\mathcal{O}(e^{-\kappa D}).
	\end{aligned}
	\label{eq:sixth_probability_remainder}
\end{equation}
Here $P_2(\chi)=(3\chi^2-1)/2$. This coefficient supplies the residual and checks of the inverse bias in section~\ref{sec:scalar_tests}; the fitted model there remains $P^{(4)}$.

For the regional charge, retaining the leading contributions of the distant transfer matrices gives
\begin{equation}
	h=\sum_{\ell\ne j}v_\ell r_\ell-\log R
	+\log\sinh(v_jR+\gamma_-+\gamma_+)+H_D(\bm x)+\mathcal{O}(e^{-\kappa D}).
	\label{eq:charge_log_leading}
\end{equation}
\begin{samepage}
We retain the growing parts of the two distant transfer matrices~\cite{KvBn}. Their product gives
	\begin{equation}
		\begin{aligned}
			H_D={}&\log\frac{r_{j-1}+r_{j+1}+|\bm y_{j-1}-\bm y_{j+1}|}{4r_{j-1}r_{j+1}}\\
			&+\frac12\log[(r_{j-1}+d_{j,-})^2-R^2]
			+\frac12\log[(r_{j+1}+d_{j,+})^2-R^2].
		\end{aligned}
	\end{equation}
\end{samepage}
Near the target constituent, $H_D$ is smooth with spatial Taylor coefficients of order $\mathcal{O}(D^{-k})$ for $k\ge1$. Since $\nabla^4$ annihilates polynomials of degree at most three, $H_D$ first contributes to the regional charge at $\mathcal{O}(D^{-4})$. The distant terms $r_\ell$ are biharmonic inside the sphere and contribute no charge. The $\log\sinh$ term admits the same expansion in angular corrections of zero mean as the probability, with uniform control of the first three radial derivatives on the fixed window. These estimates give Eq.~\eqref{eq:fourth_C}.

\subsection{Uniform charge estimate for growing radii}
\label{app:charge_matching}
For $R_0\le R\le c\,d_j^{\min}$, each distant radius satisfies $r_\ell\ge(1-c)d_j^{\min}$. Decompose its hyperbolic matrix as $e^{v_\ell r_\ell}\mathsf P_++e^{-v_\ell r_\ell}\mathsf P_-$, where $\mathsf P_\pm=\tfrac12\bigl(\begin{smallmatrix}1&\pm1\\\pm1&1\end{smallmatrix}\bigr)$. Let $\mathcal T_0$ retain only the growing parts of the two distant matrices, while keeping the target matrix exact. With $s=v_jR+\gamma_-+\gamma_+$, their product gives
\begin{equation*}
2\mathcal T_0=
e^{\sum_{\ell\ne j}v_\ell r_\ell}\frac{e^{H_D}}R\sinh s,
\qquad
2e^{-\sum_\ell v_\ell r_\ell}\mathcal T_0\ge c_*>0.
\end{equation*}

Indeed, $(r_{j\pm1}+d_{j,\pm})^2-R^2\ge4(1-c)d_{j,\pm}^2$, so $e^{H_D}/D$ is bounded above and below by positive constants for the fixed shape. Also, $e^{-v_jR}\sinh s\ge(1-e^{-2v_jR_0})/2$. These bounds prevent cancellation in the logarithm. All remaining prefactors and their first three radial derivatives grow at most polynomially in $D$. Each omitted distant factor supplies $e^{-2v_\ell r_\ell}$. Let $E_D^h$ denote $h$ minus the retained terms in Eq.~\eqref{eq:charge_log_leading}. We absorb polynomial factors into a smaller positive exponent and use $\operatorname{arcosh}\mathcal T=\log(2\mathcal T)+\mathcal O(\mathcal T^{-2})$. This gives
\begin{equation*}
\left|\partial_R^k E_D^h(R,\bm n)\right|
\le C_k e^{-\kappa D},\qquad k=0,1,2,3.
\end{equation*}
This estimate holds uniformly for $R_0\le R\le c\,d_j^{\min}$ and $\bm n\in S^2$, for all sufficiently large $D$. The constants $C_k$ and $\kappa>0$ are independent of $D$, $R$ and $\bm n$.

The same argument applies to Eq.~\eqref{eq:exact_fbar}. Indeed, the target hyperbolic matrix maps $\bm w_j$ to the vector with positive entries $\cosh[(1-\eta)v_jR]$ and $\sinh[(1-\eta)v_jR]$.
Together with the positivity of $\bm v_j$, this gives the required control of the numerator relative to the leading denominator. Consequently, the remainder in Eq.~\eqref{eq:known_shifted_green} and its first radial derivative satisfy analogous exponential bounds.

The function $H_D$ is smooth throughout the ball under consideration. After the rescaling $\bm x-\bm y_j=D\bm z$, its nonconstant part depends only on $\bm z$ and the fixed shape. Its fourth spatial derivatives are
therefore uniformly $\mathcal O(D^{-4})$, and its contribution
to the integrated charge is $\mathcal O(R^3D^{-4})$.

Set $s=v_jR+\gamma_-+\gamma_+$. Since $\gamma_\pm\ge0$, we have
\begin{equation*}
\begin{aligned}
 \log\sinh s
 &=s-\log 2+\log(1-e^{-2s}),\\
 \langle s\rangle_\Omega
 &=(v_j+a_j)R.
\end{aligned}
\end{equation*}

The Coulomb kernel identity in Eq.~\eqref{eq:gamma_integral} bounds the first three radial derivatives of $\gamma_\pm$ uniformly for $R/d_j^{\min}\le c$. The last logarithm therefore contributes at most $\mathcal{O}(R^2e^{-2v_jR})$ to Eq.~\eqref{eq:exact_sphere_C}, with constants depending on $R_0>0$. The distant $r_\ell$ terms remain biharmonic in the ball. Applying the surface operator to $-\log R+(v_j+a_j)R$ gives

\begin{equation*}
-\frac1{4\pi}(R^2\partial_R^3+2R\partial_R^2-2\partial_R)
[-\log R+(v_j+a_j)R]
=\frac{v_j+a_j}{2\pi}-\frac1{2\pi R},
\end{equation*}
which proves Eqs.~\eqref{eq:uniform_charge_matching}--\eqref{eq:uniform_charge_remainder} without extending the Taylor remainder for fixed core radii to large $R$.

For the probability, use $L=\eta v_jR+\gamma_-$, $N=(1-\eta)v_jR+\gamma_+$ and

\begin{equation*}
\mathcal F(L,N)=\frac{(1-e^{-2L})(1-e^{-2N})}{1-e^{-2(L+N)}}.
\end{equation*}
Both $L,N\ge m_\alpha R$. The function $1-\mathcal F$ and its first radial derivative are bounded by constants times $e^{-2m_\alpha R}$. The exact surface formula then gives  Eq.~\eqref{eq:uniform_probability_matching}; polynomial factors multiplying the distant exponential remainder can be absorbed into a smaller positive $\kappa$. These bounds establish the limit of increasing radius independently of the inverse expansion at fixed core radii.

\subsection{First spatial moments}
\label{app:angular}
The $\ell=1,2$ terms in Eq.~\eqref{eq:gamma_legendre} give the dipole and quadrupole parts of $\delta\gamma_d$. Let $\Pi_1$ denote projection onto spherical harmonics of angular momentum $\ell=1$. Expanding $\pi\mathcal F(L+\delta\gamma_-,N+\delta\gamma_+)/R$ and applying $\Pi_1$ retains only dipoles in the linear term. Quadratic dipole products are even and give zero; the first surviving product couples $\ell=1$ and $\ell=2$ at $\mathcal{O}(D^{-5})$. Cubic and higher terms are at most $\mathcal{O}(D^{-6})$. The same estimates hold after radial differentiation on the fixed window, giving
\begin{equation}
	\Pi_1\delta\overline{\widehat f}_\alpha
	=\frac{\pi R}{4}
	\left(\mathcal F_L\bm u_-+\mathcal F_N\bm u_+\right)\cdot\bm n
	+\mathcal{O}(D^{-5})+\mathcal{O}(e^{-\kappa D}).
	\label{eq:green_dipole}
\end{equation}
Substituting $\langle n_in_k\rangle=\delta_{ik}/3$ into the flux formula yields Eqs.~\eqref{eq:moment_kernels}--\eqref{eq:moment_fifth}.

The center derivatives used in section~\ref{sec:joint} follow by writing $\bm x=\bm c+\bm z$ and differentiating over the fixed ball $|\bm z|<R$. Integration by parts gives
\begin{equation*}
\partial_{c_k}P_\alpha(R;\bm c)
=\int_{\partial B_R(\bm c)}
 \bar\rho_\alpha n_k\,\dd S,
\end{equation*}
and
\begin{equation*}
\begin{aligned}
 \partial_{c_k}M_{\alpha,i}(R;\bm c)
 &=\frac{1}{R}
   \int_{\partial B_R(\bm c)}
   (x_i-c_i)\bar\rho_\alpha n_k\,\dd S-\frac{\delta_{ik}}{R}
   P_\alpha(R;\bm c).
\end{aligned}
\end{equation*}

At $\bm c=\bm y_j$, the leading radial density gives zero in the first identity and $S_\alpha(R)\delta_{ik}$ in the second; the first angular correction changes both by $\mathcal O(D^{-2})$. Here $S_\alpha$ is the kernel in Eq.~\eqref{eq:moment_center_kernel} at the corresponding probe phase.

On the fixed core window, the exact density and its required spatial derivatives are uniformly bounded for centers in a small fixed neighborhood. This follows from the smooth core limit and the positive phase  margins, with distant radii of order $D$. Differentiating the surface identities once more thus bounds the second center derivatives. The retained functions $P_*$, $S$ and $G^\pm$ have bounded derivatives with respect to $\bm\phi$ on the same window, and the moment model is linear in $\bm u_\pm$. These bounds give a local Lipschitz constant independent of $D$ for the Jacobian of Eq.~\eqref{eq:joint_equations}.

\section{Numerical implementation and fit criteria}\label{app:numerical_details}
For the exact sphere integrals, including the $D=2048$ tests, we remove the growing exponential from each transfer matrix before multiplication. Writing $x_j=v_jr_j$, the scaled hyperbolic entries are $(1\pm e^{-2x_j})/2$. If $\widetilde{\mathcal T}$ is half the trace of the scaled product, we compute $\ell=\log\mathcal T=\sum_j x_j+\log\widetilde{\mathcal T}$ and $h=\ell+\log(1+\sqrt{1-e^{-2\ell}})$. The probe factors are scaled in the same way so the common exponential cancels in the Green function. We propagate Taylor coefficients in $R$ through third order for the charge and use the first derivative for the probability.

We use $N$ Gauss--Legendre nodes in $z=\cos\theta$ and $2N$ equally spaced azimuths $\phi_k=(k+\tfrac12)\pi/N$, $k=0,\ldots,2N-1$. The polar angle is measured from the Cartesian $z$ axis. The azimuth is measured from the positive $x$ axis toward the positive $y$ axis. For the asymmetric family at $D=4,8,16,64$, we tested all three constituents at $\eta=0.05,0.5$. Writing $R_{\mathrm{cap},j}=d_j^{\min}/2$ for half the distance to the nearest neighbor, we used the two radii $\min(3/v_j,0.8R_{\mathrm{cap},j})$ and $R_{\mathrm{cap},j}$. Across these samples, the largest absolute change in either $C_j$ or $P_j$ from $N=24$ to $N=40$ was below $2.1\times10^{-14}$.

For comparison, at $D=4$ the outer observation sphere for constituent 1 has radius $R=5/v_0\simeq3.979$ and encloses its nearest neighbor at distance $\sqrt{0.73}D\simeq3.418$. At $\eta=0.05$, increasing $N$ from 24 to 40 changed $P_1$ and $C_1$ by $1.43\times10^{-8}$ and $3.63\times10^{-8}$ in absolute value, respectively. From $N=40$ to $N=64$ the corresponding changes were $1.91\times10^{-13}$ and $1.80\times10^{-12}$. These comparisons use the sphere integrals of the full solution.

For growing radii $R_j=\sqrt D/v_j$ at $D=32,64,128,256,512$, increasing $N$ from 32 to 48 changed the regional charges and midpoint probabilities of all three constituents by less than $3\times10^{-15}$ in absolute value.

For the baseline family, the limiting probability Jacobian for five phases at $v_0R=3$, in coordinates $(\mu_-/v_0,\mu_+/v_0,\bm\omega/v_0^4)$, has determinant $-0.0248203$. Thus this subset of the observation design already satisfies both rank conditions in Eq.~\eqref{eq:scalar_rank}.

The response tests in section~\ref{sec:scalar_tests} use 32 Gauss--Legendre polar and 64 uniform azimuthal nodes. Refinement to $48\times96$ leaves the reported values stable; for the asymmetric family at $D=128$, the relative change in $\sigma_{\min}^{P}$ is $1.49\times10^{-8}$. The comparison using a stencil with five points at $D=128$ uses step $0.002$ in the dimensionless fit parameters. At $D=16$, the probability Jacobians for this family computed by complex step differentiation and by a stencil with five points agree entrywise within $2.82\times10^{-12}$.

The twelve noiseless checks in section~\ref{sec:noisy_joint} use six cases at each of $D=32,64$. Each target endpoint is perturbed by at most $0.012$, with $d_\pm/D\in[0.8,1.25]$ and $\bm e_-\cdot\bm e_+\in[-0.6,0.7]$, followed by random rotations and translations. The initial center offsets satisfy $0.04\le v_0|\bm h|\le0.12$; convergence requires a step below $10^{-10}/v_0$ within 20 updates.

In section~\ref{sec:noisy_joint}, each trial uses the same realization of the noise throughout the center updates. At each step we integrate the error field at each phase analytically over both spheres about the current center. The fields use twelve fixed wavevectors with isotropic directions and magnitudes evenly spaced from $0.2v_0$ to $0.8v_0$. Their sine and cosine coefficients are Gaussian with zero mean and correlation $1/2$ between phases. We set the amplitude by the standard deviation $\sigma_P$ of the inner sphere probability. Starting at $v_0\bm h=(0.06,-0.04,0.05)$, we fit the unexpanded $P_*$ and the truncated moment model with unit moment weights. Convergence requires a center step below $10^{-10}/v_0$ within 20 updates. We accept only solutions with finite parameters, 	positive gaps, both probe phases inside the fitted interval, and $v_0|\bm c|<0.5$.

In section~\ref{sec:noisy_fits}, both sampling spheres remain fixed at $v_0\bm c_0=(0.06,-0.04,0.05)$ throughout the density and regional fits. A $12^3$ grid with spacing $\Delta x=2R_2/12$ gives 912 voxel centers inside the outer sphere per phase. Within each sphere we weight the density samples by $(\Delta x)^3$ for probabilities and by $(\Delta x)^3(\bm x_i-\bm c_0)/R$ for moments, with zero weight outside. Noise is independent across voxels, and we use the samples without renormalization. Both fits use the local density $-(4\pi^2)^{-1}\nabla^2\overline{\widehat f}^{\,\rm loc}_\alpha$ from Eq.~\eqref{eq:known_shifted_green}.

For the noisy benchmark in Table~\ref{tab:same_data_benchmark}, bounded weighted least squares starts at $\bm c_0$ with both distances initialized at 40 and constrained to $[6,400]$. The other parameters start locally, and both probe phases must remain in the fitted interval. We reject fits that fail to converge, yield nonfinite values or reach a bound.

For a locally linear fit with inactive bounds and a Jacobian $\mathsf J$ of full column rank, the parameter covariance estimate is $(\mathsf J^T\Sigma^{-1}\mathsf J)^{-1}$, with $\Sigma$ the data covariance~\cite{Heavens2000}. For a compression matrix $\mathsf T$ of full row rank, $\mathsf I_z\preceq\mathsf I_\rho$, with equality when the row space of $\mathsf T\Sigma_\rho^{1/2}$ contains all whitened mean derivatives.

For the noiseless fits at small separations in Table~\ref{tab:model_bias}, both distances range from 2 to 100 in units of $\beta$, and each component of the fitted $v_0\bm y_1$ lies in $[-0.5,0.5]$. We fit each neighbor direction by its azimuth in $[-\pi,\pi]$ and elevation in $[-1.4,1.4]$ radians. The endpoint margins $2\pi(\alpha_1-\xi_1)/v_0$ and $2\pi(\xi_2-\alpha_2)/v_0$ are fitted in logarithmic coordinates with each margin in $[0.05,0.5]$. These bounds apply at all four separations.

All three starts use $\bm c_0$ for the fitted center, the generating elevations and endpoint margins of $0.2$. Relative to their generating values, the $-$ and $+$ azimuths are shifted by $+0.03$ and $-0.03$ radians, respectively. For each start we add the same offset to both generating log distances $\log(v_0d_\pm)$, taking the offset successively as $0,-0.03,+0.03$. For each data representation and separation, we report the converged fit with the smallest squared whitened residual.

\begingroup
\let\originalbibnumfmt\bibnumfmt

\endgroup

\end{document}